\PassOptionsToPackage{nameinlink}{cleveref}
\documentclass[a4paper,autoref]{lipics-v2021}
\usepackage{graphicx} 

\usepackage{mathtools}
\usepackage{amsmath}
\usepackage{amssymb}
\usepackage{amsfonts}
\usepackage{amsthm}
\usepackage{bbm}

\newtheorem{problem}[theorem]{Problem}
\usepackage{thm-restate}
\usepackage{complexity}
\usepackage{algorithm}
\usepackage{algpseudocode}
\usepackage{microtype}
\usepackage{booktabs}

\algrenewcommand{\algorithmicrequire}{\textbf{Input:}}
\algrenewcommand{\algorithmicensure}{\textbf{Output:}}

\renewcommand{\epsilon}{\varepsilon}

\usepackage{blindtext}
\usepackage{hyperref}
\usepackage[capitalize,noabbrev,nameinlink]{cleveref}
\usepackage{xspace}

\newcounter{redstep}
\renewcommand{\theredstep}{\roman{redstep}}
\crefname{redstep}{step}{steps}
\Crefname{redstep}{Step}{Steps}
\creflabelformat{redstep}{(#2#1#3)}
\newcounter{redstepblock}
\newcommand{\resetsteps}{\stepcounter{redstepblock}\setcounter{redstep}{0}}
\newcommand{\redstep}[1][]{\refstepcounter{redstep}\subparagraph*{(\theredstep)\if\relax\detokenize{#1}\relax\else\ #1\fi}}

\Crefname{appendix}{Appendix}{Appendices}

\usepackage[dvipsnames]{xcolor}

\usepackage[disable]{todonotes}
\usepackage{xspace}

\author{Joseph Dorfer}{Institute of Algorithms and Theory, Graz University of Technology, Austria}{joseph.dorfer@tugraz.at}{https://orcid.org/0009-0004-9276-7870}{Austrian Science Fund (FWF) 10.55776/DOC183.}
\author{Benedikt Hahn}{Institute of Algorithms and Theory, Graz University of Technology, Austria}{benedikt.hahn@tugraz.at}{https://orcid.org/0009-0004-2325-6997}{Austrian Science Fund (FWF) 10.55776/DOC183}
\author{Jeremy C. Kirn}{Utrecht University, Utrecht, The Netherlands}{j.c.kirn@uu.nl}{https://orcid.org/0009-0009-2903-3846}{This publication is part of the project Solving Continuous Problems with Guarantees with file number VI.Vidi.213.150 of the research programme Vidi ENW which is (partly) financed by the Dutch Research Council (NWO) under the grant https://doi.org/10.61686/FHYUH87563.}
\author{Tillmann Miltzow}{Utrecht University, Utrecht, Netherlands}{t.miltzow@uu.nl}{https://orcid.org/0000-0003-4563-2864}{This publication is part of the project Solving Continuous Problems with Guarantees with file number VI.Vidi.213.150 of the research programme Vidi ENW which is (partly) financed by the Dutch Research Council (NWO) under the grant https://doi.org/10.61686/FHYUH87563.}
\author{Birgit Vogtenhuber}{Institute of Algorithms and Theory, Graz University of Technology, Austria}{birgit.vogtenhuber@tugraz.at}{https://orcid.org/0000-0002-7166-4467}{Austrian Science Fund (FWF) 10.55776/DOC183}

\authorrunning{J.~Dorfer, B.~Hahn, J.C.~Kirn, T.~Miltzow, and B.~Vogtenhuber}
\Copyright{Joseph Dorfer, Benedikt Hahn, Jeremy C. Kirn, Tillmann Miltzow, and Birgit Vogtenhuber}



\acknowledgements{This work was initiated at GGWeek 2026.}

\hideLIPIcs
\nolinenumbers

\crefname{problem}{Problem}{Problems}
\crefname{observation}{Observation}{Observations}
\crefname{claim}{Claim}{Claims}

\renewcommand{\R}{\ensuremath{\mathbb{R}}\xspace}
\DeclareMathOperator{\Col}{Col}

\DeclareMathOperator{\NCol}{NCol}
\DeclareMathOperator{\Lex}{Lex}
\DeclareMathOperator{\Rev}{Rev}
\DeclareMathOperator{\Conc}{Conc}
\DeclareMathOperator{\opt}{OPT}
\DeclareMathOperator{\val}{VAL}
\DeclareMathOperator{\viol}{VIOL}
\newcommand{\Sq}{\mathsf{Sq}}
\newcommand{\gadFrame}{\mathsf{Frame}}
\newcommand{\gadAdd}{\mathsf{Add}}
\newcommand{\gadInv}{\mathsf{Inv}}
\renewcommand{\PTAS}[0]{\ensuremath{\mathsf{PTAS}}\xspace}
\newcommand{\NPTAS}[0]{\ensuremath{\mathsf{NPTAS}}\xspace}

\newcommand{\probETR}[0]{\textup{\textsc{ETR}}\xspace}
\newcommand{\probDistinctETR}[0]{\textup{\textsc{Distinct ETR}}\xspace}
\newcommand{\probBoundedETR}[0]{\textup{\textsc{ETR-INV}}\xspace}
\newcommand{\probUnboundedETR}[0]{\textup{\textsc{Unbounded ETR-INV}}\xspace}
\newcommand{\probUnboundedDistinctETR}[0]{\textup{\textsc{Distinct ETR-INV}}\xspace}
\newcommand{\probColLogic}[0]{\textup{\textsc{Collinearity Logic}}\xspace}
\newcommand{\probDenseColLogic}[0]{\textup{\textsc{Dense Collinearity Logic}}\xspace}
\newcommand{\probPartialOrderType}[0]{\textup{\textsc{Partial Order Type Realizability}}\xspace}
\newcommand{\probDensePartialOrderType}[0]{\textup{\textsc{Dense Partial Order Type Realizability}}\xspace}
\newcommand{\probStretchability}[0]{\textup{\textsc{Partial Stretchability}}\xspace}
\newcommand{\probDenseStretchability}[0]{\textup{\textsc{Dense Partial Stretchability}}\xspace}
\newcommand{\probDenseETR}[0]{\textup{\textsc{Dense ETR-INV}}\xspace}
\newcommand{\probRankThreeMatroid}[0]{\textsc{Rank-3 Matroid} $\mathbb{R}$\textsc{-Representability}\xspace}
\newcommand{\prob}[0]{continuous constraint satisfaction problem\xspace}

\newcommand{\vpreduction}{violation-preserving reduction\xspace}
\newcommand{\vpreductions}{violation-preserving reductions\xspace}
\newcommand{\Vpreduction}{Violation-preserving reduction\xspace}
\newcommand{\ER}{\ensuremath{\exists\mathbb{R}}\xspace}
\newcommand{\MaxThreeSat}{\textsc{Max-3SAT}\xspace}
\newcommand{\ThreeSat}{\textsc{3SAT}\xspace}
\newcommand{\CSP}{\ensuremath{\textup{CSP}}\xspace}
\newcommand{\MCSP}{\ensuremath{\textup{Max-CSP}}}
\newcommand{\GCSP}{\ensuremath{\textup{Gap-CSP}}}
\newcommand{\structure}{\ensuremath{\mathcal{S}}\xspace}

\newcommand{\BigO}{\ensuremath{\mathcal{O}}\xspace}

\ExplSyntaxOn
\seq_new:N \l__spread_rows_seq
\seq_new:N \l__spread_cells_seq
\tl_new:N  \l__spread_row_tl
\tl_new:N  \l__spread_body_tl

\cs_new_protected:Npn \__spread_box:n #1
  { \makebox [ \displaywidth ] {#1} }
\cs_new_protected:Npn \__spread_typeset:n #1
  { \begin{gather*} #1 \end{gather*} }

\NewDocumentEnvironment{spread}{ +b }
  {
    \tl_clear:N \l__spread_body_tl
    \seq_set_split:Nnn \l__spread_rows_seq { \\ } {#1}
    \seq_remove_all:Nn \l__spread_rows_seq { }   \seq_map_inline:Nn \l__spread_rows_seq
      {
        \seq_set_split:Nnn \l__spread_cells_seq { & } {##1}
        \tl_set:Nn \l__spread_row_tl { \hfill }
        \seq_map_inline:Nn \l__spread_cells_seq
          { \tl_put_right:Nn \l__spread_row_tl { $\displaystyle ####1$ \hfill } }
        \tl_if_empty:NF \l__spread_body_tl
          { \tl_put_right:Nn \l__spread_body_tl { \\ } }
        \tl_put_right:Nx \l__spread_body_tl
          { \__spread_box:n { \exp_not:V \l__spread_row_tl } }
      }
    \exp_args:NV \__spread_typeset:n \l__spread_body_tl
  }
  { }
\ExplSyntaxOff

\title{Hardness of Approximation in \texorpdfstring{$\ER$}{ER}\texorpdfstring{\\[1mm]}{: }\Large{Collinearity Logic, Order Types, and Stretchability}}
\titlerunning{Hardness of Approximation in $\ER$: Collinearity Logic, Order Types, and Stretchability}
\date{September 2026}

\begin{document}

\maketitle

\begin{abstract}
    Given a set of variables and a set of constraints of the form ``$x,y$ and $z$ should be collinear, noncollinear, oriented clockwise or counterclockwise'', is it possible to place one point per variable in the plane such that all triples of points fulfill all the constraints imposed on their corresponding variables? 
    This algorithmic problem generalizes many well-known $\ER$-complete problems, such as collinearity logic and order type realizability. 
     
    Recently, Stade proved a PCP theorem for the $\ER$-complete problem \probBoundedETR, providing a starting point for studying hardness of approximation for problems in $\ER$.
    Building on this result, we study hardness of approximation for the two aforementioned problems. 
    For each problem, the goal is to fulfill as many constraints as possible.
    When given constraints on only a subset of all possible triples of variables, then collinearity logic and order type realizability are $\ER$-complete to approximate within some 
    specific accuracy.
    In the process of showing $\ER$-hardness of approximation, we provide a toolbox with multiple problems similar to \probBoundedETR that are also $\ER$-hard to approximate.
    
    Conversely, if at least a constant fraction of all $\binom{n}{3}$ triples are constrained, then collinearity logic and order type realizability admit a \PTAS. 
    This rules out $\ER$-hardness of approximation for these problems, assuming $\P \neq \ER$.
    Our approximation schemes combine a regularity lemma for semialgebraic hypergraphs with an approximation scheme for dense constraint satisfaction problems.
    Extending this approach, we finally obtain a \PTAS for dense instances of pseudoline stretchability, in which the crossing patterns of a constant fraction of all triples of pseudolines are prescribed.
\end{abstract}

\section{Introduction}

\subparagraph{Points in the plane.}
Finite point sets in the plane are among the most fundamental objects in
computational geometry. Voronoi diagrams, triangulations,
graph drawings, polygons, and many geometric data structures are all built
on top of them. The combinatorial structure of a point set may be
expressed in collinearity logic or captured as an order type, dually equivalent to a pseudoline arrangement. It has long been known
that deciding whether such a combinatorial description can be realized
exactly by an actual point set is \mbox{\ER-complete~\cite{davisConstraintNetworksTopological1999, mnevUniversalityTheorems1988, shorStretchabilityPseudolines1991}}. In this paper we ask what happens if we allow a small amount of error in the realization. Can it then be found in polynomial time, or does the problem
remain \ER-hard? We take guidance from the theory of $\NP$-hardness of approximation.

\subparagraph{Approximation.}
When faced with \NP-hardness of solving a maximization problem exactly, one natural response is to seek an algorithm computing solutions whose values are within $(1-\epsilon)$ of the optimal value, for some accuracy $\epsilon$ given as part of the input. This is an approximation algorithm with an approximation ratio of $(1-\epsilon)$. If this algorithm runs in polynomial time for each fixed accuracy $\epsilon > 0$, then it is a polynomial-time approximation scheme (\PTAS) for this problem \cite{vaziraniApproximationAlgorithms2003}. 

Early researchers in the field of approximation algorithms often found that they could not devise a \PTAS for some optimization problems, such as $\MaxThreeSat$, neither could they show that the existence of such a \PTAS implied anything unlikely, such as $\P = \NP$ \cite{trevisan2014inapproximability}.
A major breakthrough was obtained with
the $\PCP$ theorem \cite{arora1998probabilistic,arora1998proof}, which allows one to build a reduction $f$ from $\ThreeSat$ to $\MaxThreeSat$ in a way that satisfiable $\Phi$ are mapped to satisfiable $f(\Phi)$, while unsatisfiable $\Phi$ are mapped to $f(\Phi)$ for which it is possible to satisfy at most a $(1-\varepsilon)$ fraction of its clauses, introducing a gap of $\varepsilon$ between satisfiable and unsatisfiable formulas. This implies that it is $\NP$-hard to approximate $\MaxThreeSat$ to within accuracy $\varepsilon' < \varepsilon$, and using gap-preserving reductions one can extend this hardness to other optimization problems, thereby ruling out the possibility of a $\PTAS$ for these problems unless $\P = \NP$ \cite{aroraLund1997hardness, Arora_Barak_2009}.

Recently, an analogous gap-introducing reduction established that it is $\ER$-hard to approximate the problem $\probBoundedETR$ to within some fixed accuracy \cite{stadeProbabilisticallyCheckableProofs2026}. 
In this work, we extend this $\ER$-hardness of approximation along gap-preserving reductions to various $\ER$-complete problems, including geometric optimization problems involving collinearity logic satisfiability and order type realizability. Note that the gap established in \cite{stadeProbabilisticallyCheckableProofs2026} for $\probBoundedETR$ is very small, but any improvement would automatically improve the gaps we establish here. 

Conversely, we also show that when instances of collinearity logic or order type realizability are dense, then there is a $\PTAS$ approximating these problems.
The same holds for the classic stretchability problem. 
\Cref{tab:results} gives an overview of our results. We focus on these problems because of the central role they play as source problems for showing $\ER$-hardness of geometric problems \cite{schaeferExistentialTheoryReals2024}. Indeed, we hope our results will facilitate further study of approximation complexity of $\ER$-complete problems. In order to state our results precisely, we introduce some preliminary notions and some novel definitions.

\begin{table}[htb]
    \centering
\caption{Hardness gaps for general instances compared with approximation schemes for dense instances. Exact versions of all listed problems are $\ER$-complete~\cite{abrahamsenArtGalleryProblem2022,kimRepresentingMatroidsReals2024,davisConstraintNetworksTopological1999,mnevUniversalityTheorems1988,shorStretchabilityPseudolines1991}, the last three even on complete instances (where a constraint is given for every triple).}
    \label{tab:results}
    \small
    \renewcommand{\arraystretch}{1.2}
    \setlength{\tabcolsep}{3.5pt}
    \begin{tabular}{@{}lll@{}}
        \toprule
        Problem & General instances & Dense instances \\
        \midrule
        \probBoundedETR & gap $\varepsilon$~\cite{stadeProbabilisticallyCheckableProofs2026} (starting point) & \PTAS (\cref{thm:dense-etr-ptas}) \\
        \probUnboundedDistinctETR & gap $\varepsilon/11328$ (\cref{thm:unbounded-distinct-etr-hard}) & -- \\
        \probColLogic & gap $\varepsilon/271872$ (\cref{thm:partial-coll-logic}) & \PTAS (\cref{thm:dense-coll-logic-ptas}) \\
        \probPartialOrderType & gap $\varepsilon/271872$ (\cref{thm:partial-order-type}) & \PTAS (\cref{thm:dense-order-type-ptas}) \\
        \probStretchability & -- & \PTAS (\cref{thm:dense-stretchability-ptas}) \\
        \bottomrule
    \end{tabular}
\end{table}

\subsection{An Introduction to the Existential Theory of the Reals}

The complexity class $\ER$ is composed of all decision problems that reduce in polynomial time to the \emph{existential theory of the reals} (\probETR), the problem of deciding if a system of polynomial equations, with integer coefficients written in binary, has a real-valued solution \cite{S10}. 
Equivalently, this is the class of all problems possessing a real verification algorithm in which yes instances are certified by a string in $\R^*$, rather than $\{0,1\}^*$, as is the case for $\NP$ \cite{EvdHM20,kirn2026equivalent,BCSS98}. 
In this way, we may view $\ER$ as the continuous extension of $\NP$, and indeed $\NP \subseteq \ER \subseteq \PSPACE$ \cite{C88, C88b}.
Note that OpenAI recently announced without peer review that \ER is in the counting hierarchy~\cite{OpenAI2026ETRinCH}.
Already more than 200 problems have been identified as $\ER$-complete, attesting to its importance \cite{schaeferExistentialTheoryReals2024}. Indeed, $\ER$ naturally captures the complexity of many problems in computational geometry.

\subsection{Gap Problems and Gap Reductions}

A \emph{constraint satisfaction problem} $\CSP(\structure)$ is specified by a relational structure $\structure = (D,\mathcal{R})$, which is a domain $D$ together with a finite set $\mathcal{R}$ of relations $R \subseteq D^n$ that specify the available types of constraints. Instances of $\CSP(\structure)$ are given by a finite set of variables $\mathcal{V}$ together with a finite multiset $\Phi$ of constraints of the form $R(x_1,\dots,x_n)$ for some relation $R \in \mathcal{R}$ applied to variables $x_i \in \mathcal{V}$. The goal is to decide if there is a variable assignment $\varphi : \mathcal{V} \to D$ satisfying each of the constraints of $\Phi$, 
by which we mean $(\varphi(x_1),\dots,\varphi(x_n)) \in R$. Many computational problems may be expressed as constraint satisfaction problems \cite{chen2009rendezvous}. For example, $\ThreeSat$ has domain $D = \{0,1\}$ and constraints of the form 
\[
\begin{array}{l@{\qquad\qquad}l}
    R_{0,3}(x,y,z) \equiv (x \vee y \vee z) & R_{1,3}(x,y,z) \equiv (\neg x \vee y \vee z) \\[1.5ex]
    R_{2,3}(x,y,z) \equiv (\neg x \vee \neg y \vee z) & R_{3,3}(x,y,z) \equiv (\neg x \vee \neg y \vee \neg z).
\end{array}
\]

Each constraint satisfaction problem induces an optimization problem $\MCSP(\structure)$ in which for each instance $\Phi$, we seek a solution $\varphi : \mathcal{V} \to D$ that satisfies as many constraints of~$\Phi$ as possible. We denote by $|\Phi|$ the number of constraints in $\Phi$ and by $\opt(\Phi)$ the maximum number of constraints of~$\Phi$ that can be simultaneously satisfied. 
To show it is hard to approximate optimal solutions $\varphi$, it suffices to show that it is hard to approximate the value $\opt(\Phi)$.
This is formalized with promise problems, specifically, gap problems \cite{goldreich2006promise}.

For any $0 \leq a < b \leq 1$, the gap problem $\GCSP(\structure)^b_a$ has instances of the same form $\Phi$ as $\CSP(\structure)$, together with the promise that $\val(\Phi) \in [0,a] \cup [b,1]$, where $\val(\Phi) = \opt(\Phi)/|\Phi|$ is the maximum possible fraction of satisfied constraints of $\Phi$. 
Approximating $\MCSP(\structure)$ within accuracy $\epsilon < 1 - a/b$ would decide $\GCSP(\structure)^b_{a}$,
so if it is hard to decide the latter then it is hard to approximate the former.

In what follows we deal exclusively with gap problems of gap $(1-\epsilon,1)$, so we will conflate $\CSP(\structure)$ and $\GCSP(\structure)^1_{1-\epsilon}$, referring to the former as the \emph{exact variant} and the latter as the \emph{$\epsilon$-gap variant}. For a complexity class $\mathcal{C}$, we will say that $\CSP(\structure)$ has a \emph{$\mathcal{C}$-hardness gap of $\epsilon$} if its $\epsilon$-gap variant is $\mathcal{C}$-hard. We extend such hardness gaps along a strong form of gap-preserving reduction \cite{vaziraniApproximationAlgorithms2003,goldreich2006promise} that we call a \emph{\vpreduction}. Letting $\viol(\Phi) = |\Phi| - \opt(\Phi)$ be the minimum number of constraints that are violated, we define such reductions as follows.

\begin{definition}[\Vpreduction]\label{def:vp-reduction}
    A \emph{\vpreduction with constant blowup factor $k \geq 1$} from  $\CSP(\structure_1)$ to $\CSP(\structure_2)$ is a polynomial-time algorithm $f$ that maps every instance $\Phi$ of $\CSP(\structure_1)$ to an instance $f(\Phi)$ of $\CSP(\structure_2)$ such that
\begin{spread}
        |f(\Phi)| = k|\Phi| & \text{and} & \viol(f(\Phi)) = \viol(\Phi).
    \end{spread}
\end{definition}

Note that such reductions compose, and the blowup factor of the composition is the product of the original blowup factors. If $f$ has blowup factor $k$, then $\val(f(\Phi)) = 1 - \frac{1-\val(\Phi)}{k}$ for all instances $\Phi$, so $f$ is a gap-preserving reduction from the $\epsilon$-gap variant of $\CSP(\structure_1)$ to the $\epsilon/k$-gap variant of $\CSP(\structure _2)$ for all $\epsilon \in (0,1]$, which gives us the following.

\begin{observation}\label{lem:gap-reduction-hard}
    If there exists a violation-preserving reduction with blowup factor $k$ from a problem $\CSP(\structure_1)$ to a problem $\CSP(\structure_2)$, and $\CSP(\structure_1)$ has a $\mathcal{C}$-hardness gap of $\epsilon$, then $\CSP(\structure_2)$ has a $\mathcal{C}$-hardness gap of $\epsilon/k$ for all $\epsilon \in (0,1].$
\end{observation}

\subsection{Approximating Continuous Constraint Satisfaction Problems}

To express $\ER$-complete problems, we allow constraint satisfaction problems $\CSP(\structure)$ with infinite domains $D$ 
such as the real line $\R$, the closed interval $[1/2,2]$, and the real plane~$\R^2$. However, we restrict attention to semialgebraic constraints, those that are first-order definable in the ordered ring of real numbers. The resulting \emph{continuous constraint satisfaction problems} are then guaranteed to be in $\ER$ \cite{miltzow2024continuous, bodirsky2017numericCSP,bodirsky2012semialgebraic}.

All constraints in this paper involve at most three variables.
For a fixed $\delta \in (0,1]$, we call an instance with $n$ variables \emph{dense} if it has at least $\delta\binom{n}{3}$ pairwise distinct constraints.
We denote the restriction of a problem to dense instances by the prefix \textsc{Dense}.
Our first collection of problems are modifications or combinations of $\probBoundedETR$ and $\probDistinctETR$, restricted forms of $\probETR$ that are convenient for reductions \cite{abrahamsenArtGalleryProblem2022,kimRepresentingMatroidsReals2024}.

\begin{problem}{\probBoundedETR, \probUnboundedETR, and \probUnboundedDistinctETR}
\label{def:etr-inv}
\phantom{v}
\begin{itemize}
    \item \textbf{Constraints} are of the following forms for some variables $X,Y,Z \in \mathcal{V}$ and may repeat
    \[
    X = 1\textup{ (identity}) \qquad XY = 1\textup{ (inversion}) \qquad X+Y = Z\textup{ (addition})
    \]
    \item \textbf{Variable assignments} for \probBoundedETR instances must take values in $[\frac{1}{2},2]$, while assignments for \probUnboundedETR and  \probUnboundedDistinctETR instances may take values in $\R$.
    In addition, we require assignments for $\probUnboundedDistinctETR$ to be injective, so that distinct variables are assigned distinct values.
\end{itemize}
\end{problem}

Under the widely-held belief that $\NP \neq \ER$, it is meaningful to ask if there is an approximation algorithm for an $\ER$-complete \prob that runs in \emph{nondeterministic} polynomial time. For example, it is possible to approximate $\probBoundedETR$ to any accuracy $\epsilon > 1/2$ in nondeterministic polynomial time \cite{stadeProbabilisticallyCheckableProofs2026}. Similar drops in the complexity of approximation to classes above $\P$ have been observed previously \cite{goldreich1998lattice, mossel2002complexity, aharonov2005lattice}. For our purposes it is useful to formalize the following notion.

\begin{definition}[\PTAS, \NPTAS]
    A polynomial-time approximation scheme for $\CSP(\structure)$ is an algorithm $\mathcal{A}$ such that for each instance $\Phi$ of $\CSP(\structure)$ and each $\epsilon > 0$, $\mathcal{A}(\Phi,\epsilon) = \varphi$ satisfies at least $(1-\epsilon)\opt(\Phi)$ of the constraints of $\Phi$. Moreover, for each fixed accuracy $\epsilon >0$, the algorithm $\mathcal{A}$ runs in polynomial time.
    
    A nondeterministic polynomial-time approximation scheme $\mathcal{A}$ takes an additional witness $w \in \{0,1\}^{\poly(|\Phi|)}$ as input and only needs to output an assignment that satisfies at least $(1-\epsilon)\opt(\Phi)$ of the constraints of $\Phi$ for at least one witness string in $\{0,1\}^{\poly(|\Phi|)}$.
    
    If $\CSP(\structure)$ is continuous, then for each variable $x_i$, the assignment $\varphi(x_i)$ is a real algebraic number that is represented as an integer polynomial of which $\varphi(x_i)$ is a root, together with a rational isolating interval for this root. 
\end{definition}

This representation of real algebraic numbers enables polynomial-time verification that assignments satisfy constraints, as described in \cite{mishra1990arithmetic}. 
From Theorem 3 of \cite{stadeProbabilisticallyCheckableProofs2026}, we know that there is some $\epsilon$ for which $\probBoundedETR$ does not have $(1-\epsilon)$-approximate solutions with polynomially many bits, so $\probBoundedETR$ does not have an $\NPTAS$ unconditionally. 
In general, the relationship between approximation schemes and $\ER$-hardness gaps is expressed conditionally in the following observation.

\begin{observation}\label{lem:ptas-no-gap}
    If $\CSP(\structure)$ admits an $\NPTAS$, then for each $\epsilon \in (0,1]$, the $\epsilon$-gap variant of $\CSP(\structure)$ can be decided in nondeterministic polynomial time, so $\CSP(\structure)$ does not have an $\ER$-hardness gap of $\epsilon$ unless $\NP = \ER$. Similarly, if $\CSP(\structure)$ admits a $\PTAS$, then $\CSP(\structure)$ does not have an $\ER$-hardness gap unless $\P = \ER$.
\end{observation}

\subsection{Collinearity Logic, Order Types, and Stretchability}

The collinearity of three points has been investigated since antiquity in Euclidean, affine, and projective geometry \cite{Heath1921history, CoxeterGreitzer1967, Coxeter1987projective, Berger1987geometry}. Despite this, it was not until the turn of the 21st century that constraint satisfaction problems with collinearity constraints were considered in an effort to understand spatial reasoning \cite{davisConstraintNetworksTopological1999}. The resulting \emph{collinearity logic} allows both collinearity and noncollinearity constraints that apply to triples of points in $\R^2$.

\begin{problem}{\probColLogic}
\label{def:colinearity}
\phantom{v}
\begin{itemize}
\item \textbf{Constraints} are of the following forms for some distinct variables $X,Y,Z \in \mathcal{V}$, and every set of three variables appears in at most one constraint
    \[
    \Col(X, Y, Z) \textup{ (collinearity}) \qquad \NCol(X, Y, Z)\textup{ (noncollinearity})
    \]
    \item \textbf{Variable assignments} are injective functions $\varphi : \mathcal{V} \to \mathbb{R}^2$. \end{itemize}
\end{problem}

\begin{figure}[t]
    \centering
    \includegraphics[trim=0 11.5pt 0 0,clip]{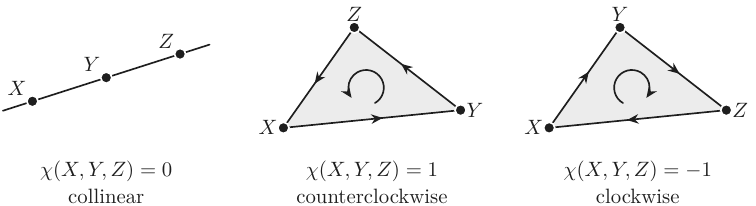}\caption{The three orientation constraints on an ordered triple $(X,Y,Z)$. Swapping two variables of the triple exchanges counterclockwise and clockwise orientations.}
    \label{fig:OrientationConstraints}
\end{figure}

\emph{Orientation constraints} refine collinearity constraints by describing how points are noncollinear, specifying that they are oriented counterclockwise or clockwise, as in \Cref{fig:OrientationConstraints}. 
Formally, the \emph{orientation} $\chi(p,q,r) \in \{-1,0,1\}$ of points $p,q,r \in \R^2$ is the sign of $\det(q-p,r-p)$, which is $1$ if $(p,q,r)$ is oriented counterclockwise, $-1$ if it is oriented clockwise, and $0$ if $p,q,r$ are collinear.
Partially specified instances with orientation constraints are \emph{partial order types} \cite{Schaefer2021fixed, KunzelRollin2024SGE}.

\begin{problem}{\probPartialOrderType}
\label{def:ordertype}
\phantom{v}
\begin{itemize}
\item \textbf{Constraints} are of the following forms for some distinct variables $X,Y,Z \in \mathcal{V}$, and every set of three variables appears in at most one constraint
    \[
    \chi(X, Y, Z) = \begin{cases}
        \phantom{-}0 &\textup{ (collinearity})\\
        \phantom{-}1 &\textup{ (counterclockwise})\\
        -1& \textup{ (clockwise})
    \end{cases}
    \]
    \item \textbf{Variable assignments} are injective functions $\varphi : \mathcal{V} \to \mathbb{R}^2$. \end{itemize}
\end{problem}

\begin{figure}[t]
    \centering
    \includegraphics{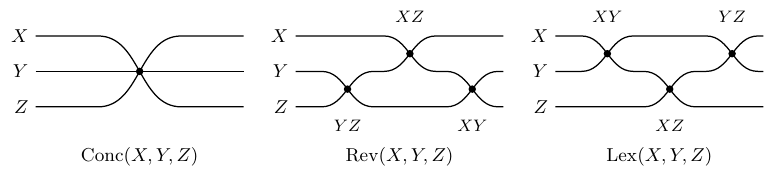}
    \caption{The three crossing patterns of pseudolines $X<Y<Z$, which are ordered from top to bottom on the far left.}
    \label{fig:CrossingPatterns}
\end{figure}

A \emph{pseudoline arrangement} is a collection of $x$-monotone curves in the plane, called \emph{pseudolines}, any two of which cross exactly once.
It is \emph{stretchable} if there is an arrangement of straight lines with the same combinatorial structure.
(The combinatorial type is defined using $\Lex$, $\Rev$, and $\Conc$  below.)
Deciding stretchability is one of the first and most prominent $\ER$-complete problems~\cite{mnevUniversalityTheorems1988,shorStretchabilityPseudolines1991,schaeferExistentialTheoryReals2024}.
Order the pseudolines from top to bottom on the far left, which for lines is the order of increasing slopes.
For any three pseudolines $X<Y<Z$, the crossing of $X$ and $Z$ lies between the other two crossings.
Writing $XY$ for the crossing of $X$ and $Y$, the three pseudolines thus cross either in the order $XY,XZ,YZ$ from left to right, denoted by $\Lex(X,Y,Z)$, in the order $YZ,XZ,XY$, denoted by $\Rev(X,Y,Z)$, or in a common point, denoted by $\Conc(X,Y,Z)$; see \cref{fig:CrossingPatterns}.
For simple arrangements, these \emph{crossing patterns} of all triples determine the arrangement~\cite{felsnerWeilSweepsArrangementsSignotopes2001}.
This leads to the following problem, in which only some crossing patterns are prescribed.
If every triple is constrained by $\Lex$ or $\Rev$, the problem is the stretchability of simple arrangements.

\begin{problem}{\probStretchability}
\label{def:stretchability}
\phantom{v}
\begin{itemize}
    \item \textbf{Constraints} are given together with a linear order $<$ on $\mathcal{V}$.
    Each constraint prescribes one of the following crossing patterns for some variables $X<Y<Z$:
    \[
    \Lex(X,Y,Z) \qquad \Rev(X,Y,Z) \qquad \Conc(X,Y,Z)
    \]
    Every set of three variables appears in at most one constraint.
    \item \textbf{Variable assignments} map the variables to non-vertical lines in $\R^2$ whose slopes are strictly increasing along $<$.
\end{itemize}
\end{problem}

\subsection{Contribution and Overview}

In this paper, we establish $\ER$-hardness gaps, henceforth simply hardness gaps, for a number of the above problems, and we devise polynomial-time approximation schemes for problems with structured instances.

Our starting point is the hardness gap of \probBoundedETR established in \cite{stadeProbabilisticallyCheckableProofs2026}, which we extend to other problems along \vpreductions (\cref{sec:GapHardnessResults}).
Along the way, we show that restricting variable assignments of \probBoundedETR instances to $[1/2,2]$ can be avoided, even when assignments must be injective (\cref{sec:distinct-etr-overview}).
This yields the first constant-size hardness gaps for geometric $\ER$-complete problems.

\begin{theorem}\label{thm:main-hardness}
    There is an $\varepsilon > 0$ such that \probUnboundedDistinctETR, \probColLogic, and \probPartialOrderType have a hardness gap of $\varepsilon$, for the last two problems even when non-injective assignments are allowed.
\end{theorem}

The instances produced by our reductions to \probColLogic and \probPartialOrderType have a linear number of constraints in the number of variables.
We show that, conversely, these problems admit a \PTAS (\cref{sec:dense-order-type-ptas}) when restricted to dense instances ($\geq \delta\binom{n}{3}$ pairwise distinct constraints for some $\delta\in(0,1]$), and that this extends to \probBoundedETR (\cref{sec:dense-etr-ptas}) and to stretchability (\cref{sec:stretchability-ptas}), one of the most classical geometric $\ER$-complete problems.
Our approximation schemes for geometric problems combine a regularity lemma for semialgebraic hypergraphs with an approximation scheme for dense constraint satisfaction problems.

\begin{theorem}\label{thm:main-ptas}
    For every fixed $\delta \in (0,1]$, \probDenseETR, \probDenseColLogic, \probDensePartialOrderType, and \probDenseStretchability admit a \PTAS.
\end{theorem}

These are among the first polynomial-time approximation schemes for $\ER$-complete problems, with a precedent in the approximation of rectilinear crossing numbers \cite{foxPachSuk2019rectilinear}. An orthogonal notion of approximation is considered in \cite{DFMS22}, where all constraints must be approximately satisfied.

\section{Hardness Gaps for \probColLogic and \probPartialOrderType}
\label{sec:GapHardnessResults}
In this section, we prove \cref{thm:main-hardness}.
We first reduce \probBoundedETR to \probUnboundedDistinctETR (\cref{sec:distinct-etr-overview}), and then \probUnboundedDistinctETR to \probColLogic (\cref{sec:partial-col-logic}) and to \probPartialOrderType (\cref{sec:part-order-type}).

\subsection{A \vpreduction to \probUnboundedDistinctETR}\label{sec:distinct-etr-overview}

To supply the input instances for the reductions in \cref{sec:partial-col-logic,sec:part-order-type}, we show that restricting variable assignments of \probBoundedETR instances to $[1/2,2]$ can be avoided, even when assignments must be injective.

\begin{theorem}\label{thm:unbounded-distinct-etr-hard}
    There is a \vpreduction with factor $11328$ that maps every \probBoundedETR instance to a \probUnboundedDistinctETR instance $\Gamma$ without repeated constraints or repeated variables in a constraint.
    Moreover, some injective assignment to $\R\setminus\{0,1\}$ is optimal for $\Gamma$ among all assignments.
\end{theorem}

We prove \cref{thm:unbounded-distinct-etr-hard} by composing two \vpreductions via \probUnboundedETR (\cref{lem:unbounded-etr-hard,lem:unbounded-distinct-etr-hard}); as blowup factors multiply, this gives the factor $64\cdot 177 = 11328$.
Both reductions use a squaring gadget, which we describe first.

\subsubsection{The Squaring Gadget}\label{app:square}
Given three variables $X, Y$ and $o$, the \emph{squaring gadget} $\Sq(X,Y;o)$ is the following system of constraints.
Every use of this gadget in a construction introduces fresh variables $s,t,u,v,w,z,r,k$. 
\begin{equation}
\begin{array}{rcl@{\qquad\qquad}rcl}
X+o&=&s,&s+o&=&t,\\
su&=&1,&tv&=&1,\\
v+w&=&u,&wz&=&1,\\
t+r&=&z,&X+k&=&r,\\
X + Y &=&k.&&&
\end{array}
\end{equation}
The constraints enforce that $Y=X^2/o$ except for some exceptional values; in particular, $o=1$ gives $Y=X^2$:

\begin{restatable}{lemma}{lemSq}\label{lem:sq}
Every real solution of $\Sq(X,Y;o)$ has $o\ne0$ and $Y=X^2/o$.
Conversely, for every $o\ne0$ and $X\notin\{-o,-2o\}$, the gadget has a solution.
\end{restatable}
\begin{proof}
The equations give $s=X+o$, $t=X+2o$, with $s,t\ne0$, and
\[
 u=\frac1s,\qquad v=\frac1t,\qquad
 w=u-v=\frac{o}{st}.
\]
Since $wz=1$, necessarily $w\ne0$ and hence $o\ne0$. Therefore
\[
 z=\frac{(X+o)(X+2o)}{o},\qquad
 r=z-t=\frac{X^2}{o}+2X,\qquad Y=r-2X=\frac{X^2}{o}.
\]
These formulas also prove the converse.
\end{proof}

For the distinctness proof of \cref{lem:unbounded-distinct-etr-hard}, it is useful to list all values that the fresh variables take for an input $X$ and fixed $o=1$:
\begin{equation}\label{eq:square_gadget_values}
X+1, X+2, \frac1{X+1},\frac1{X+2},\frac1{(X+1)(X+2)}, X^2 + X, X^2+2X, X^2+3X+2.
\end{equation}
These are distinct rational functions of $X$, although they can coincide at some
particular values. Later we choose parameters avoiding all such exceptional values.

\subsubsection{Removing the Bounds}\label{app:unbounded-etr-hard}

\begin{lemma}\label{lem:unbounded-etr-hard}
    There is a \vpreduction with factor $64$ that maps every \probBoundedETR instance to an \probUnboundedETR instance without identity constraints.
\end{lemma}

\begin{proof}
Starting with an \probBoundedETR instance $\Phi$ with $m$ constraints, we construct an instance $\Psi$, equivalent to $\Phi$, even when allowing variables to be assigned arbitrary values from $\mathbb{R}$.
Additionally, in $\Psi$ no constraint is an identity constraint.
To obtain $\Psi$, we introduce a block $\mathcal{B}_C$ of 64 constraints for every constraint $C$ in $\Phi$. 
The block is constructed in four steps.

\resetsteps
\redstep[Local constants]\label{step:bnd-units} Add the following constraints in three fresh variables $h_C,o_C,t_C$ to $\mathcal{B}_C$.
\begin{spread}
    o_C o_C = 1, & h_C + h_C = o_C, & o_C + o_C = t_C
\end{spread}
This gives us access to local copies of one half $(h_C)$, one $(o_C)$ and two $(t_C)$, up to a common factor $-1$ or $+1$.

\redstep[Interval constraints]\label{step:bnd-square} For any variable $X$ that appears in $C$, add squaring gadgets
\begin{spread}
    \Sq(\ell,\ell';o_C), & \Sq(u,u';o_C),
\end{spread}
and the two constraints
\begin{spread}
    h_C + \ell' = X, & X+u' = t_C
\end{spread}
to $\mathcal{B}_C$.
Here, $\ell, \ell', u$ and $u'$ are fresh variables. 
The constraints enforce $o_CX \in [\frac{1}{2},2]$ since $\ell = \sqrt{o_CX-\frac{1}{2}}$ and $u = \sqrt{2-o_CX}$.
\redstep[Original constraints]\label{step:bnd-constraint} We add $C$ itself to $\mathcal{B}_C$, except if $C$ is an identity, then add instead
\begin{spread}
    X + o_C = t_C.
\end{spread}
\redstep[Padding]\label{step:bnd-pad} Pad the block with constraints so that it contains the maximum number of $3 + 3 \cdot 20 + 1 = 64$ constraints. 

\subparagraph*{}To obtain a \vpreduction with factor $64$, it suffices to show that every assignment of one instance yields an assignment of the other violating at most as many constraints.
First, let $\varphi$ be an assignment of $\Phi$ to values in $[\frac{1}{2},2]$.
We define an assignment $\psi$ of $\Psi$ with $\psi(X) = \varphi(X)$ for variables in $\Phi$, as well as $\psi(o_C) = 1, \psi(h_C) = 1/2, \psi(t_C)=2$ for each $C$ and using the implied values for the variables in \cref{step:bnd-square}.
In particular, by \cref{lem:sq}, the square gadgets can be satisfied.
Therefore, $\psi$ satisfies every block $\mathcal{B}_C$ for which $\varphi$ satisfies $C$, and all but one constraint (the one added in \cref{step:bnd-constraint}) of every other block.

Conversely, let $\psi$ be any assignment of $\Psi$ to real numbers.
For each fully satisfied block $\mathcal{B}_C$, let $s_C \coloneqq \psi(o_C) \in \{-1,+1\}$.
For each original variable $X$ (of $\Phi$) in a fully satisfied block $\mathcal{B}_C$, set $\varphi(X) = s_C \psi(X)$, and to $1$ if $X$ is not contained in a fully satisfied block.
This is well-defined because \cref{step:bnd-square} ensures that $s_C \psi(X) \in [\frac{1}{2},2]$, for \emph{any} fully satisfied block $\mathcal{B}_C$ containing $X$, so all $s_C$ are equal.
Finally, the constraint $C'$ from \cref{step:bnd-constraint} in each fully satisfied block $\mathcal{B}_C$ ensures that $C$ in $\Phi$ is satisfied by $\varphi$:
\begin{align*}
    \psi(X) + \psi(Y) = \psi(Z)  \quad\Longleftrightarrow \quad&s_C \cdot \psi(X) + s_C \cdot \psi(Y) = s_C \cdot \psi(Z)\\
    \psi(X) \cdot \psi(Y) = 1 \quad\Longleftrightarrow\quad &s_C^2 \cdot \psi(X) \cdot \psi(Y) = \psi(X) \cdot \psi(Y) = 1\\
    \psi(X) + s_C = 2s_C \quad\Longleftrightarrow\quad & s_C \cdot \psi(X) = s_C^2 = 1
\end{align*}
Since the blocks partition the constraints of $\Psi$, for every constraint $C$ violated by $\varphi$, there is at least one constraint in $\mathcal{B}_C$ violated by $\psi$.
\end{proof}

\subsubsection{Enforcing Distinct Values}\label{app:unbounded-distinct-etr-hard}

\begin{lemma}\label{lem:unbounded-distinct-etr-hard}
    There is a \vpreduction with factor $177$ that maps every \probUnboundedETR instance without identity constraints to a \probUnboundedDistinctETR instance $\Gamma$ without repeated constraints or repeated variables in a constraint.
    Moreover, some injective assignment to $\R\setminus\{0,1\}$ is optimal for $\Gamma$ among all assignments.
\end{lemma}

\begin{proof}
We prove \cref{lem:unbounded-distinct-etr-hard} by reduction from an \probUnboundedETR instance $\Psi$ with $m$ constraints but without identity constraints (as produced by \cref{lem:unbounded-etr-hard}).
We construct a \probUnboundedDistinctETR instance $\Gamma$ with $177m$ constraints, none of which are identity constraints or repeated, and show:
\begin{enumerate}[(a)]
    \item\label{it:dist-decode} for every (not necessarily injective) assignment $\gamma$ of $\Gamma$, there is an assignment $\psi$ of $\Psi$ violating at most as many constraints as $\gamma$, and
    \item\label{it:dist-encode} for every assignment $\psi$ of $\Psi$, there is an injective assignment $\gamma$ of $\Gamma$ with values in $\R\setminus\{0,1\}$ violating at most as many constraints as $\psi$.
\end{enumerate}
Hence, the minimum number of violated constraints of $\Gamma$ is achieved by an injective assignment avoiding $\{0,1\}$, and it equals that of $\Psi$.
This proves the moreover-part of \cref{lem:unbounded-distinct-etr-hard} and that the reduction is a \vpreduction with factor $177$.

We construct $\Gamma$ by introducing a block $\mathcal{B}_C$ of 177 constraints for every constraint $C$ in $\Psi$. 
Before doing so, let us describe the only variables that are shared between different blocks.

\resetsteps
\redstep[Global unit]\label{step:dist-unit} Add a fresh global variable $o$ that represents the unit $1$ (but might take other non-zero values). All further calculations are performed with respect to $o$.
\redstep[Global variable split]\label{step:dist-global-split} To ensure existence of optimal variable assignments that are distinct, we cannot add any original variable $X$ from $\Psi$ to $\Gamma$.
Instead, we introduce two new variables $A_X, B_X$ which \emph{represent} $X = \frac{(A_X + B_X)}{o}$.

\subparagraph*{}In what follows, we will think of each variable $X$ of $\Psi$ as fixed to some value $\psi(X) \in \mathbb{R}$ and $o$ as some free non-zero parameter $\sigma \in \mathbb{R}$. 
Then, the value $\alpha_X \in \mathbb{R}$ of $A_X$ can be freely chosen, while $B_X$ takes on the value $\sigma \cdot \psi(X) - \alpha_X$. 
For the remaining construction, let $C$ be some constraint in $\Psi$. 
We construct the block $\mathcal{B}_C$ in four steps.

\redstep[Local variable split]\label{step:dist-local-split} For \emph{every occurrence} of a variable $X$ in $C$ (potentially multiple times for the same variable), add three addition constraints
\begin{spread}
    X_1 + X_2 = t_1, & A_X + t_2 = t_1, & X_3 + t_2 = B_X
\end{spread}
where $X_1,X_2, X_3, t_1, t_2$ are fresh variables.
These constraints guarantee a local split $X_1 + X_2 + X_3 = A_X + B_X$.
Here, we again think about this split as allowing us to choose $X_1$ and $X_2$ freely as parameters $\tau_X, \nu_X \in \mathbb{R}$, while $X_3$ will be $\sigma \cdot \psi(X) - \tau_X - \nu_X$.
The second and third variable occurrence in $C$ (if present) get split variables $(Y_1,Y_2,Y_3)$ and $(Z_1,Z_2,Z_3)$ with parameters $\tau_Y, \nu_Y$ and $\tau_Z, \nu_Z$.
\redstep[Addition gadget]\label{step:dist-add}
Let $C$ be an addition constraint of the form $X + Y = Z$ with split variables 
$(X_1, X_2, X_3)$, $(Y_1, Y_2, Y_3)$ and $(Z_1, Z_2, Z_3)$ as above.
Since $\Gamma$ may not contain a zero-valued variable, we enforce the addition 
\begin{equation*}\label{eq:add_rewrite}\tag{$\ast$}
    X_1+Y_1-Z_1+X_2+Y_2-Z_2+X_3+Y_3-Z_3=0
\end{equation*}
through a chain of partial sums $h_0, h_1, \ldots, h_8,h_9 = h_0$ (nine fresh variables) that returns to $h_0$.
Let $v_i$ be the $i$th variable in \eqref{eq:add_rewrite}. 
For each, we add one constraint:
\begin{spread}
    h_{i-1} + v_i = h_i \ \  \text{ if $v_i$ appears positive},&
    h_{i} + v_i = h_{i-1} \ \  \text{ if $v_i$ appears negative}.
\end{spread}
These equations imply that $h_i$ represents the sum of the first $i$ terms in \eqref{eq:add_rewrite} up to the additive offset given by $h_0$ (which can be chosen freely as any $\eta \in \mathbb{R}$).
Reusing $h_9 = h_0$ ensures the zero-sum.
\redstep[Inversion gadget]\label{step:dist-inv}
Let $C$ be an inversion constraint of the form $XY = 1$ with local split variables $(X_1,X_2,X_3)$ and $(Y_1,Y_2,Y_3)$ for $X$ and $Y$.
Add the constraints from the six square gadgets
\begin{spread}
    \Sq(X_i, p_i^X;o) & \Sq(Y_j, p_j^Y;o)
\end{spread}
where the $p_i^X$ and $p_j^Y$ are new variables and $o$ is the global unit.
Thus, $p_i^X$ and $p_j^Y$ represent $X_i^2/o$ and $Y_j^2/o$.
Next, for each of the nine pairs $(i,j)$ add the constraints 
\begin{spread}
X_i + Y_j = \ell_{ij}, & \Sq(\ell_{ij},p_{ij}^{XY};o), & p_i^X + p_j^Y = u_{ij}, & u_{ij} + q_{ij} = p_{ij}^{XY}
\end{spread}
where, again, the $\ell_{ij}, u_{ij}, q_{ij}$ and $p_{ij}^{XY}$ are new variables.
These constraints guarantee $q_{ij} = \frac{2 X_i Y_j}{o}$, which allows us to express the desired formula $\frac{(X_1 + X_2 + X_3)\cdot (Y_1 + Y_2 + Y_3)}{o} = o$ as 
\begin{equation*}\label{eq:prod_rewrite}\tag{$\ast \ast$}
    q_{11} + q_{22} + q_{33} + q_{12} + q_{23} + q_{31} + q_{13} + q_{21} - o + q_{32} = o.
\end{equation*}
As in the addition gadget, we express the left-hand side using variables $s_i$ for $i=2,\ldots,9$ that represent the partial sum of the first $i$ terms. 
More explicitly, denoting by $v_i$ the $i$th variable in \eqref{eq:prod_rewrite}, we add the constraints
\begin{spread}
    q_{11} + q_{22} = s_2, & s_{i-1} + v_i = s_i \text{ for $i=3,\ldots,8$}, & s_9 + o = s_8, & s_9 + q_{32} = o.
\end{spread}

\redstep[Padding]\label{step:dist-pad} If $C$ is an addition constraint, pad $\mathcal{B}_C$ with addition constraints on three fresh variables each until it contains $177$ constraints.
If $C$ is an inversion constraint, its block already contains $6 + 6\cdot 9 + 9 \cdot 12 + 9 = 177$ constraints.

\subparagraph*{}We show that the reduction satisfies the required properties.
First off, there are clearly no identity constraints in the resulting instance $\Gamma$ and no variable occurs twice in a constraint. 
Further, to see that none of the constraints are repeated, note that it suffices to show that no constraints are repeated within a block, as each constraint in a block $\mathcal{B}_C$ contains at least one variable that does not appear outside of that block.
The claim then follows since every constraint in a block relates a unique set of variables, which can simply be checked by hand.
We are left with proving (\ref{it:dist-decode}) and (\ref{it:dist-encode}), and begin with the simpler one.

\subparagraph*{Proof of (\ref{it:dist-decode})} Let $\gamma$ be any assignment of $\Gamma$ and define the assignment $\psi$ of $\Psi$ by
\begin{equation*}
\psi(X) = 
    \begin{cases}
    {\displaystyle \frac{\gamma(A_X) + \gamma(B_X)}{\gamma(o)}}\quad& \text{ if } \gamma(o) \neq 0,\\
    \gamma(A_X) + \gamma(B_X) \quad& \text{ if } \gamma(o) = 0.
    \end{cases}
\end{equation*}
It suffices to show that $\psi$ satisfies every constraint $C$ whose block $\mathcal{B}_C$ is fully satisfied by $\gamma$:
Then, for every constraint $C$ violated by $\psi$, there is at least one constraint in $\mathcal{B}_C$ violated by $\gamma$.
A fully satisfied addition block $\mathcal{B}_C$ ensures $A_X + B_X + A_Y + B_Y = A_Z + B_Z$, so $\psi$ satisfies $C$, whether $\gamma(o)$ equals zero or not.
An inversion block can only be fully satisfied if $\gamma(o) \neq 0$, since none of its square gadgets can be satisfied otherwise.
It then ensures $(A_X + B_X)(A_Y + B_Y) = o^2$, so $\psi(X) \cdot \psi(Y) = 1$.

\subparagraph*{Proof of (\ref{it:dist-encode})} Fix an assignment $\psi$ of $\Psi$.
It remains to prove that there is an injective assignment $\gamma$ of $\Gamma$ with values in $\R\setminus\{0,1\}$ that violates at most as many constraints as $\psi$.

Recall the free parameters from the reduction: The global parameters $\sigma$ (the value of $o$), $\alpha_X \in \mathbb{R}$ (the value of $A_X$), as well as the local parameters $\tau_X,\nu_X,\tau_Y,\nu_Y,\tau_Z,\nu_Z \in \mathbb{R}$ and values $\eta \in \mathbb{R}$ of $h_0$-variables in addition blocks.
Fixing the values of all free parameters, and given $\psi$, the values of all variables in $\Gamma$ follow.
Indeed, for any choice of these parameters for which no squaring gadget gets an input value $-o$ or $-2o$ (recall \cref{lem:sq}), one can satisfy all constraints in a block $\mathcal{B}_C$ where $C$ is satisfied by $\psi$ and all but one constraint in the blocks for which $C$ is not satisfied by $\psi$.
Hence, every such choice violates at most as many constraints of $\Gamma$ as $\psi$ violates in $\Psi$.
We will assume that the only possibly unsatisfied constraints are 
\begin{spread}
    h_0 + Z_3  = h_8, & \text{ and } & s_9 + q_{32} = o
\end{spread} 
in addition and inversion-blocks respectively.
For fixed $\psi$, this allows us to write each variable $x$ in $\Gamma$ as a function $f_x$ of the free parameters.
A choice of the free parameters produces a valid variable assignment if it avoids all of the following
\begin{itemize}
    \item $f_x$ agrees with $-\sigma$ or $-2\sigma$ for any input variable $x$ of a squaring gadget,
    \item $f_x - f_y$ takes on the value $0$ for two distinct variables $x,y$ in $\Gamma$,
    \item $f_x$ takes the value $0$ or $1$ for any variable $x$.
\end{itemize}
It turns out (and we argue this below), that the $f_x$ are \emph{distinct non-constant rational functions} in the free parameters, and all of them are distinct from $-\sigma$ and $-2\sigma$.
Since a non-constant rational function takes a fixed value only on a measure zero region of its possible inputs (and two distinct rational functions only agree on a measure zero region), the parameter region that avoids all (finitely many) previous forbidden regions of parameters has full measure.
Therefore, some choice of free parameters gives an injective assignment $\gamma$ of $\Gamma$ with values in $\R\setminus\{0,1\}$ that violates at most as many constraints as $\psi$.

While this contradicts the requirement that no variable should be assigned to 1, we set $\sigma=1$  (the free parameter of the global unit $o$) for the remaining proof.
All upcoming arguments would work analogously for any other non-zero value for $\sigma$ but we choose $\sigma=1$ to simplify the formulas for the $f_x$.
With this, it is sufficient to prove that the $f_x$ (with the input $\sigma=1$ fixed) are distinct non-constant rational functions in the free parameters.
In what follows, we simply use $x$ to denote $f_x$ to avoid nested subscripts.
Recall that the global variable split (\cref{step:dist-global-split}) implies that 
\begin{spread}
    A_X = \alpha_X, & B_X = \psi(X) - \alpha_X,
\end{spread}
while for each original variable $X$ in a constraint $C$ of $\Psi$, we have the split variables (\cref{step:dist-local-split})
\begin{spread}
    X_1 = \tau_X, & X_2 = \nu_X, & t_1 = \tau_X + \nu_X, & t_2 = \tau_X + \nu_X - \alpha_X, & X_3 = \psi(X) - \tau_X - \nu_X.
\end{spread}
Now, for an addition block as in \cref{step:dist-add}, we have
\begin{spread}
    h_0 = \eta, & h_1 = \eta + \tau_X, & h_2 = \eta + \tau_X + \tau_Y, & h_3 = \eta + \tau_X + \tau_Y - \tau_Z, & h_4 = \eta + \tau_X + \tau_Y - \tau_Z + \nu_X, \\
    h_5 = \eta + \tau_X + \tau_Y - \tau_Z + \nu_X + \nu_Y, & h_6 = \eta + \tau_X + \tau_Y - \tau_Z + \nu_X + \nu_Y - \nu_Z, \\
    h_7 = \eta + \psi(X) + \tau_Y - \tau_Z + \nu_Y - \nu_Z, & h_8 = \eta + \psi(X) + \psi(Y) - \tau_Z - \nu_Z.
\end{spread}
None of these functions coincide with each other, and since the additive parameter $\eta$ only appears in this block, none of the nine functions agree with those from another block.
Here, our reason for the interlaced summation order in \cref{eq:add_rewrite} becomes apparent: If, for example, $X_1, X_2, X_3$, were summed up first, we would have $h_3 = h_0 + \psi(X)$, leading to a collision in the case $\psi(X) = 0$.

Finally, let us consider the variables in an inversion block (\cref{step:dist-inv}) for a constraint $XY = 1$ as a function of the free parameters.
We will again see that every variable depends on at least one of the local parameters $\tau_X, \nu_X, \tau_Y, \nu_Y$, ensuring that their functions are distinct from those of any other blocks.
The only variables (outside of square gadgets) whose functions do not contain quadratic terms are the $\ell_{ij}$ which are
\begin{equation*}
    \ell_{11} = \tau_X + \tau_Y, \quad \ldots \quad \ell_{32} = \psi(X)-\tau_X - \nu_X + \nu_Y, \quad \ell_{33} = \psi(X) - \tau_X - \nu_X + \psi(Y)-\tau_Y - \nu_Y.
\end{equation*}
The remaining functions all have quadratic terms and the only ones without parameters from both $X$ and $Y$ are
\begin{spread}
    p_1^X = \tau_X^2, & p_2^X = \nu_X^2, & p_3^X = (\psi(X)-\tau_X - \nu_X)^2,
\end{spread}
and the analogous $p_j^Y$.
The variables introduced as part of the square gadgets for the $p_i^X$ can be expressed as univariate rational functions in $\tau_X, \nu_X$, or  $(\psi(X)-\tau_X-\nu_X)$ (recall~\eqref{eq:square_gadget_values}) and are easily seen to be distinct from the previous functions. 
Analogous arguments for the $p_j^Y$ and the fact that the upcoming functions all contain parts from both $X$  and $Y$ show that the functions of these square gadget variables are unique.
Among the remaining functions, the only ones without mixed quadratic terms are those of the $u_{ij}$
\begin{equation*}
    u_{11} = \tau_X^2 + \tau_Y^2, \enskip \ldots \enskip u_{32} = (\psi(X)-\tau_X - \nu_X)^2 + \nu_Y^2, \enskip u_{33} = (\psi(X)-\tau_X - \nu_X)^2 + (\psi(Y)-\tau_Y - \nu_Y)^2.
\end{equation*}
Next, the $p_{ij}^{XY}$ contain both mixed quadratic terms and quadratic monomials of one variable
\begin{equation*}
    p_{11}^{XY} = (\tau_X + \tau_Y)^2, \enskip \ldots \enskip p_{32}^{XY} = (\psi(X)-\tau_X - \nu_X + \nu_Y)^2, \enskip p_{33}^{XY} = (\psi(X) - \tau_X - \nu_X + \psi(Y)-\tau_Y - \nu_Y)^2.
\end{equation*}
For their definition, we again used square gadgets, whose internal variables can be expressed as univariate rational functions in the $\ell_{ij}$.
The variables among those that are linear in the $\ell_{ij}$, as well as the ones that are true rational functions (top two lines of \cref{eq:square_gadget_values}) can be easily checked for distinctness from all preceding (and upcoming) functions.
The remaining variables in this square gadget contain the monomial $\ell_{ij}^2$ which also appears in $p_{ij}^{XY} = \ell_{ij}^2$, but differ from it in their linear terms.
They also differ from the upcoming functions $q_{ij}$ and $s_i$ since the latter only have mixed quadratic terms.
Finally, to distinguish the $q_{ij}$ and $s_i$ among each other, we restrict to their quadratic terms and write them in matrix form with the rows corresponding to parameters $\tau_X$ and $\nu_X$ and the columns corresponding to $\tau_Y$ and $\nu_Y$.
An entry represents the coefficient of the corresponding monomial.

\begin{equation*}
    \begin{gathered}
        q_{11}\colon\ 2\begin{pmatrix}1&0\\0&0\end{pmatrix},\quad
        q_{12}\colon\ 2\begin{pmatrix}0&1\\0&0\end{pmatrix},\quad
        q_{13}\colon\ 2\begin{pmatrix}-1&-1\\0&0\end{pmatrix},\quad
        q_{21}\colon\ 2\begin{pmatrix}0&0\\1&0\end{pmatrix},\quad
        q_{22}\colon\ 2\begin{pmatrix}0&0\\0&1\end{pmatrix},\\
        q_{23}\colon\ 2\begin{pmatrix}0&0\\-1&-1\end{pmatrix},\quad
        q_{31}\colon\ 2\begin{pmatrix}-1&0\\-1&0\end{pmatrix},\quad
        q_{32}\colon\ 2\begin{pmatrix}0&-1\\0&-1\end{pmatrix},\quad
        q_{33}\colon\ 2\begin{pmatrix}1&1\\1&1\end{pmatrix},\\
        s_2\colon\ 2\begin{pmatrix}1&0\\0&1\end{pmatrix},\quad
        s_3\colon\ 2\begin{pmatrix}2&1\\1&2\end{pmatrix},\quad
        s_4\colon\ 2\begin{pmatrix}2&2\\1&2\end{pmatrix},\quad
        s_5\colon\ 2\begin{pmatrix}2&2\\0&1\end{pmatrix},\\
        s_6\colon\ 2\begin{pmatrix}1&2\\-1&1\end{pmatrix},\quad
        s_7\colon\ 2\begin{pmatrix}0&1\\-1&1\end{pmatrix},\quad
        s_8\colon\ 2\begin{pmatrix}0&1\\0&1\end{pmatrix},\quad
        s_9\colon\ 2\begin{pmatrix}0&1\\0&1\end{pmatrix}.
    \end{gathered}
\end{equation*}
All matrices are nonzero and pairwise different, except that $s_8$ and $s_9$ share their matrix.
These two differ by a constant additive $1$-term instead.

We have shown that the variables in a single inversion block have distinct formulas in the free parameters, finishing the argument that all variables are expressed through distinct rational functions, and therefore the proof that one can choose the parameters such that all variables are distinct while violating at most as many constraints as $\psi$.
\end{proof}

\subsection{Hardness Gap for \probColLogic}\label{sec:partial-col-logic}
We reduce \probUnboundedDistinctETR to \probColLogic here and adapt the reduction to \probPartialOrderType in \cref{sec:part-order-type}.
This proves the following theorem.

\begin{theorem}\label{thm:partial-coll-logic}\label{thm:partial-order-type}
    There are \vpreductions with factor $24$ from \probUnboundedDistinctETR instances with the properties in \cref{thm:unbounded-distinct-etr-hard} to \probColLogic instances and to \probPartialOrderType instances.
    This remains true when non-injective assignments are allowed for \probColLogic and \probPartialOrderType.
\end{theorem}

\subsubsection{Gadgets}\label{app:col-gadgets}
Our reduction uses the following three gadgets.
They use the fixed variables $0,1,\infty,0_\infty$, and every gadget introduces fresh variables.

\subparagraph*{Frame gadget}
For a constraint $C$, the \emph{frame gadget} $\gadFrame(C)$ consists of the following constraints on two fresh variables $u$ and $u_\infty$.
\begin{spread}
    \Col(0,1,u), & \Col(0,\infty,u), & \NCol(0,u,u_\infty), & \NCol(\infty,0_\infty,u)\\
    \NCol(0,1,u_\infty), & \NCol(\infty,0,u_\infty), & \NCol(\infty,1,u_\infty), & \Col(\infty,0_\infty,u_\infty)\\
    \Col(0,u,X), & \NCol(\infty,u_\infty,X) \quad \text{ for every variable $X$ in $C$}
\end{spread}
These constraints ensure that $0,1,\infty$ are distinct points on a line $\ell_\mathbb{R}$, that the line $\ell_\infty$ through $\infty$ and $0_\infty$ differs from $\ell_\mathbb{R}$, and that every variable $X$ of $C$ lies on $\ell_\mathbb{R}$ but not on $\ell_\infty$.

\subparagraph*{Addition gadget}
For variables $X,Y,Z$, the \emph{addition gadget} $\gadAdd(X,Y,Z)$ consists of the following constraints on four fresh variables $a,b,c,d$.
\begin{spread}
    \Col(\infty, 0_\infty, a), & \Col(\infty, 0_\infty, b), & \NCol(0,a,b), & \NCol(0,a,\infty), & \NCol(0,b,\infty)\\
    \Col(\infty, c, d), & \Col(0,b,c), & \Col(X,a,c), & \Col(Y,b,d), & \Col(Z,a,d)
\end{spread}
The first row ensures that $a$ and $b$ are two distinct points on $\ell_{\infty}$, both different from $\infty$.
The second row then ensures collinearities between $a,b,c,d$ and $0,X,Y,Z$ as needed for the von Staudt-construction, see \cref{fig:von-staudt}(a).

\subparagraph*{Inversion gadget}
For variables $X,Y$, the \emph{inversion gadget} $\gadInv(X,Y)$ consists of the following constraints on four fresh variables $p,q,r,s$.
\begin{spread}
    \Col(\infty, 0_\infty, p), & \Col(\infty, 0_\infty, q), & \NCol(0,p,q)\\
    \Col(0, r, s), & \NCol(0, r, p), & \NCol(0,s,q)\\
    \Col(X,r,q), & \Col(1,r,p), & \Col(1,s,q), & \Col(Y,s,p)
\end{spread}
The first line ensures that $p,q$ are two distinct points on $\ell_\infty$.
Together with the third line, the second line ensures that $p,q \neq \infty$ (as otherwise $r$ or $s$ would lie on $\ell_\mathbb{R}$) and that $0,r,s$ are collinear.
The third line finishes the von Staudt-construction for inversion, see \cref{fig:von-staudt}(b), ensuring that $XY = 1$, when converting the positions of $X$ and $Y$ to real values.

\subsubsection{The Reduction}
    Let $\Gamma$ be an instance of \probUnboundedDistinctETR with $m$ constraints over the variable set $\mathcal{V}$.
    We reduce to a \probColLogic-instance $I$.
    We assume that $\Gamma$ has the properties from \cref{thm:unbounded-distinct-etr-hard}.
    In particular, there is an injective assignment $\gamma : \mathcal{V} \to \mathbb{R} \setminus \{0,1\}$ that attains the minimum number of violated constraints among all assignments.
    To show that the reduction is a \vpreduction with factor $24$, it suffices to show that \textbf{(a)} every injective assignment of $\Gamma$ yields an assignment of $I$ violating at most as many constraints, and that \textbf{(b)} every (not necessarily injective) assignment of $I$ yields an assignment of $\Gamma$ violating at most as many constraints.
    Our reduction uses the von Staudt-construction (see for example~\cite{matousekIntersectionGraphsSegments2014}).

    \resetsteps
    \redstep[Fixed variables]\label{step:col-fixed}
    Let $0,1,\infty, 0_\infty$ be four \emph{fixed variables}, for which we (later) ensure that any satisfying assignment of those variables to points in the plane place $0,1,\infty$ on a common line (the ``real line''), and $\infty, 0_\infty$ on a different common line (the ``line at infinity'').
    \redstep[Original variables]\label{step:col-original}
    For every variable $X$ in $\Gamma$, we introduce a variable of the same name in $I$; its assignment to a point on the real line will encode its value in $\Gamma$. 

    \subparagraph*{}
Let $C$ be some constraint in $\Gamma$.
    We define a block of constraints $\mathcal{B}_C$ that geometrically ensures that $C$ is satisfied by the coordinates of the points on the real line that the respective variables are mapped onto.
    \redstep[Frame]\label{step:col-frame}
    We add the frame gadget $\gadFrame(C)$ with two fresh variables $u,u_\infty$.
    It ensures that $0,1,\infty$ are distinct points on a line $\ell_\mathbb{R}$, that the line $\ell_\infty$ through $\infty$ and $0_\infty$ differs from $\ell_\mathbb{R}$, and that every variable $X$ of $C$ lies on $\ell_\mathbb{R}$ but not on $\ell_\infty$.

\begin{figure}[h]
        \centering
        \begin{minipage}[b]{0.53\textwidth}
            \centering
            \includegraphics[width=\linewidth]{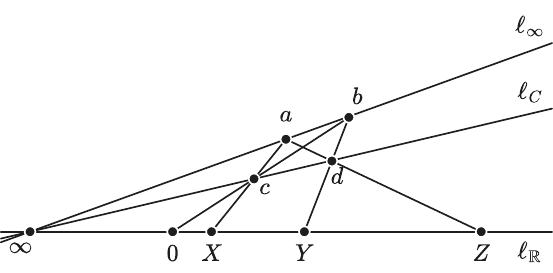}\\[2pt]
            {\small (a)}
        \end{minipage}\hfill
        \begin{minipage}[b]{0.44\textwidth}
            \centering
            \includegraphics[width=\linewidth]{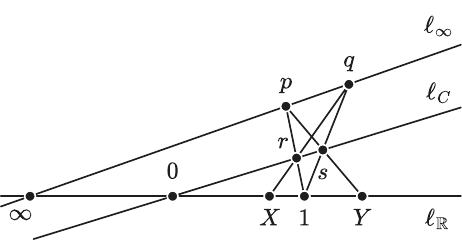}\\[2pt]
            {\small (b)}
        \end{minipage}
        \caption{The von Staudt gadgets for (a) addition and (b) inversion ensure that $X+Y=Z$ and $XY=1$, respectively, after a projective transformation that sends $\ell_\infty$ to infinity. The addition gadget works even when some of the variables sit on $\ell_\mathbb{R}$ and to the left of $\infty$.}
        \label{fig:von-staudt}
    \end{figure}

    \redstep[Arithmetic]\label{step:col-add}\label{step:col-inv}
    If $C$ is an addition constraint $X+Y=Z$, we add the addition gadget $\gadAdd(X,Y,Z)$ with four fresh variables $a,b,c,d$, and if $C$ is an inversion constraint $XY=1$, we add the inversion gadget $\gadInv(X,Y)$ with four fresh variables $p,q,r,s$.
    These gadgets implement the von Staudt-constructions for addition and inversion, see \cref{fig:von-staudt}.

    \redstep[Padding]\label{step:col-pad}
    Finally, if $C$ is an inversion constraint, we add two collinearity constraints on six fresh variables to its block.
    This ensures that every block has exactly $24$ constraints.
    \subparagraph*{\phantom{v}}
    Having described the reduction, we turn to proving that it achieves what we promised.
    First, one can check by hand that every triple of variables appears in at most one constraint of $I$.
    Next we turn to proving that the reduction is a \vpreduction.
    In our proof we will not argue the correctness of the von Staudt-construction itself, and instead refer to Matou\v{s}ek \cite{matousekIntersectionGraphsSegments2014} for a thorough treatment.
    
    \subparagraph*{Proof of (a)}
Let $\gamma : \mathcal{V} \to \mathbb{R} \setminus \{0,1\}$ be an injective assignment of $\Gamma$.
    We construct an assignment $\rho$ of variables in $I$ to points in $\mathbb{R}^2$.
    Let $o\notin\{0,1\}$ be some real value that is not in the image of $\gamma$.
    We set 
    \begin{spread}
        \rho(\infty) = (1- o,0), \quad \rho(0) = (0,0), \quad \rho(1) = (1,0),
    \end{spread}
    thereby enforcing that $\ell_\mathbb{R}$ coincides with the line $y=0$.
    Next, every original variable $X$ of $\Gamma$ is placed using a projection of $\gamma(X)$:
    \begin{spread}
        \rho(X)=\pi(\gamma(X)), \quad \text{using} \quad \pi(x) \coloneqq \left(\frac{x(o-1)}{o-x},0\right)
    \end{spread}
Here, $\pi$ is the unique projective transformation from $\mathbb{R}\cup\{\infty\}$ to $\ell_\mathbb{R}$ that sends $0,1,\infty$ to $\rho(0),\rho(1),\rho(\infty)$.\footnote{This projection appears here, since the correctness proof of the von Staudt-construction first applies a projective transformation that sends $\ell_\infty$ to infinity~\cite{matousekIntersectionGraphsSegments2014}; on $\ell_\mathbb{R}$, this transformation is the inverse of $\pi$.}
Injectivity of $\gamma$ and $\pi$, and the fact that $\gamma$ does not map to $0$ or $1$ guarantees that $\rho$ is injective thus far.
    We next set $\rho(0_\infty)$ to some point not on $y=0$, and assign all frame variables (see \cref{step:col-frame}) some unoccupied distinct points $\rho(u)$ and $\rho(u_\infty)$ on $\ell_\mathbb{R}$ and $\ell_\infty$ respectively.
    This ensures that the frame constraints in every block are satisfied.
    
    For an addition constraint $C$ of the form $X+Y=Z$, we introduce two unoccupied distinct points for $\rho(a),\rho(b)$ on $\ell_\infty$, and set $\rho(c)$ and $\rho(d)$ to intersection points of lines between $\ell_\mathbb{R}$ and $\ell_\infty$ as in \cref{fig:von-staudt}(a).
    For an inversion constraint $C$ of the form $XY = 1$, we similarly introduce $\rho(p), \rho(q)$ and then set $\rho(r)$ and $\rho(s)$ to intersection points as in \cref{fig:von-staudt}(b).
    Choosing $\rho(a), \rho(b)$ (or $\rho(p), \rho(q)$) generically ensures that $\rho$ stays injective.
    It is easy to check that these choices satisfy all noncollinearity constraints of a block.
    Due to the correctness of the von Staudt-construction, the final (non-padding) constraint in a block $\mathcal{B}_C$ (which requires the points $\rho(\infty), \rho(c), \rho(d)$ (or $\rho(0), \rho(r), \rho(s)$) to be collinear) is satisfied if and only if $\gamma$ satisfies the constraint $C$.
    Therefore, the corresponding constraint in a block $\mathcal{B}_C$ is the only one that is potentially unsatisfied (padding constraints can trivially be satisfied by extending $\rho$ accordingly).
    Thus, $\rho$ satisfies every block $\mathcal{B}_C$ for which $\gamma$ satisfies $C$, and all but one constraint of every other block and therefore violates as many constraints as $\gamma$.

    \subparagraph*{Proof of (b)}
Let $\rho$ be any (not necessarily injective) assignment of $I$.
    If no block is fully satisfied, we may choose $\gamma$ arbitrarily.
    Otherwise, the frame constraints of a fully satisfied block ensure that the fixed variables are positioned as expected on two lines $\ell_\mathbb{R}$ and $\ell_\infty$.
    The frame constraints in a fully satisfied block $\mathcal{B}_C$ further enforce that the variables of $C$ are placed on $\ell_\mathbb{R}$.
    Let $\pi_\rho$ be the unique projective transformation from $\mathbb{R}\cup\{\infty\}$ to $\ell_\mathbb{R}$ that sends $0,1,\infty$ to $\rho(0),\rho(1),\rho(\infty)$ (in (a), this is $\pi$).
    We set $\gamma(X) \coloneqq \pi_\rho^{-1}(\rho(X))$ if $\rho(X) \in \ell_\mathbb{R}\setminus\{\rho(\infty)\}$, and $\gamma(X) \coloneqq 0$ otherwise.
    Note that $\gamma$ might not be injective but by correctness of the von Staudt-construction, any constraint $C$ whose block $\mathcal{B}_C$ is fully satisfied by $\rho$, is satisfied by $\gamma$.
    Since the blocks partition the constraints of $I$, for every constraint $C$ violated by $\gamma$, there is at least one constraint in $\mathcal{B}_C$ violated by $\rho$.

\subsection{Hardness Gap for \probPartialOrderType}\label{sec:part-order-type}
We slightly adapt the preceding \vpreduction in \cref{sec:partial-col-logic} from a \probUnboundedDistinctETR instance $\Gamma$ to a \probColLogic instance $I$ so that it yields an equivalent \probPartialOrderType instance $I'$ instead.
    To this end, we simply replace each constraint in $I$ by an admissible \probPartialOrderType constraint.
    Since every order type constraint implies the collinearity or noncollinearity constraint it replaces, every assignment violates at most as many constraints of $I$ as of $I'$.
    Hence, the converse direction from \cref{sec:partial-col-logic} carries over directly, also for non-injective assignments.
    Before arguing the other direction, we describe the substitutions that yield $I'$ from $I$.
    \resetsteps
    \redstep[Collinearities]
    Any constraint $\Col(X,Y,Z)$ is replaced by the constraint 
    \begin{equation*}
        \chi(X,Y,Z) = 0.
    \end{equation*}
    As both kinds of constraint are satisfied if and only if $X,Y$ and $Z$ are collinear, this replacement only changes the syntax.
    \redstep[Noncollinearities]\label{step:noncollinear}
    While noncollinearity constraints are more general than either of the two noncollinearity constraints that we have access to for \probPartialOrderType, our reduction in \cref{sec:partial-col-logic} was formulated in a way that one can fix one of the two orientations (counterclockwise or clockwise) for every triple with a noncollinearity constraint, without losing generality.
    We may assume after applying a projective transformation that the layout of the fixed variables is as in \cref{fig:von-staudt}, and that all variables that are not on $\ell_\infty$ lie on the same side of $\ell_\infty$.
    For the frame constraints, we may then assume that $0_\infty$ lies to the right of $\infty$ on $\ell_\infty$, and that $u$ and $u_\infty$ are placed slightly to the right of $\infty$ on $\ell_\R$ and $\ell_\infty$.
    This gives the following valid substitutions:
    \begin{spread}
        \NCol(0,u,u_\infty) \to \chi(0,u,u_\infty) = -1 & \NCol(\infty,0_\infty,u) \to \chi(\infty,0_\infty,u) = -1 \\
         \NCol(0,1,u_\infty) \to \chi(0,1,u_\infty) = 1 & \NCol(\infty, 0, u_\infty) \to \chi(\infty, 0, u_\infty) = 1\\
         \NCol(\infty,1,u_\infty) \to \chi(\infty,1,u_\infty)=1 &  \NCol(\infty,u_\infty, X) \to \chi(\infty,u_\infty,X) = -1
    \end{spread}
    For the addition gadget, we may choose to place $a$ between $\infty$ and $b$ on $\ell_\infty$, and both on the right, without loss of generality.
    This yields
    \begin{spread}
        \NCol(0,a,b) \to \chi(0,a,b) = -1 & \NCol(0,a,\infty) \to \chi(0,a,\infty) = 1\\ \NCol(0,b,\infty) \to \chi(0,b,\infty) = 1
    \end{spread}
    Similarly, for an inversion gadget, we may assume that the three points $\infty,p,q$ appear in this order from left to right on $\ell_\infty$. Then again, the following substitutions are valid.
    \begin{spread}
        \NCol(0,p,q) \to \chi(0,p,q) = -1 & \NCol(0, r, p) \to \chi(0, r, p) =1 \\ \NCol(0,s,q) \to \chi(0,s,q) = 1\\
    \end{spread}

    \paragraph*{} 
    For the missing step of the correctness proof, let $\gamma : \mathcal{V} \to \mathbb{R} \setminus \{0,1\}$ be an injective assignment of $\Gamma$.
    We construct an assignment $\rho$ for $I'$ as in \cref{sec:partial-col-logic}, while additionally imposing the above constraints which we assumed to justify the substitutions.
    Indeed, this is possible, since the construction of $\rho$ in \cref{sec:partial-col-logic} did not depend on the order of $a,b$ or $p,q$ along $\ell_\infty$, as well as the exact placement of the $u_\infty$.
    Then, the same arguments given in \cref{sec:partial-col-logic} combined with the validity of the above substitutions yield that $\rho$ satisfies every block for which $\gamma$ satisfies $C$, and all but one constraint of every other block.
    \qed

\begin{proof}[Proof of \cref{thm:main-hardness}]
    By \cref{lem:gap-reduction-hard}, the hardness gap of \probBoundedETR~\cite{stadeProbabilisticallyCheckableProofs2026} carries over along the \vpreductions of \cref{thm:unbounded-distinct-etr-hard,thm:partial-coll-logic}.
\end{proof}

\section{Approximating Dense Instances in Polynomial Time}\label{sec:ptas} 

In this section we prove \cref{thm:main-ptas}, which states that in contrast to general \probColLogic, \probPartialOrderType, and \probBoundedETR, their dense variants admit a \PTAS; it follows from \cref{thm:dense-coll-logic-ptas,thm:dense-stretchability-ptas,thm:dense-etr-ptas} below.
By \cref{lem:ptas-no-gap} this implies that, while these dense variants are $\ER$-hard to solve exactly, they do not have a hardness gap.
In \cref{sec:dense-order-type-ptas}, we give a \PTAS for dense instances with arbitrary sign constraints, which covers both \probDenseColLogic and \probDensePartialOrderType.
In \cref{sec:stretchability-ptas}, we extend it to \probDenseStretchability, and in \cref{sec:dense-etr-ptas}, we give a \PTAS for \probDenseETR.

\subsection{A \PTAS for \probDensePartialOrderType}\label{sec:dense-order-type-ptas}

\begin{theorem}\label{thm:dense-coll-logic-ptas}\label{thm:dense-order-type-ptas}
    For every fixed $\delta \in (0,1]$, \probDenseColLogic and \probDensePartialOrderType admit a \PTAS.
\end{theorem}

We prove \cref{thm:dense-coll-logic-ptas} via a common generalization.
Recall that $\chi(p,q,r) \in \{-1,0,1\}$ denotes the orientation of a triple $(p,q,r)$ of points in $\R^2$.
A \emph{sign constraint} on distinct variables $X,Y,Z$ is a constraint $\chi(X,Y,Z) \in A$ for some nonempty set $A \subseteq \{-1,0,1\}$.
Thus, $\Col(X,Y,Z)$ is the sign constraint with $A=\{0\}$, $\NCol(X,Y,Z)$ the one with $A=\{-1,1\}$, and the constraints of \probPartialOrderType are those with $|A|=1$.

\begin{lemma}\label{lem:dense-sign-ptas}
    Fix $\delta \in (0,1]$.
    There is a \PTAS for the following problem:
    Given $n$ variables and at least $\delta\binom{n}{3}$ sign constraints on them, every set of three variables appearing in at most one constraint, find an injective assignment of the variables to points in $\R^2$ that maximizes the number of satisfied constraints.
\end{lemma}

\begin{proof}[Proof of \cref{thm:dense-coll-logic-ptas} from \cref{lem:dense-sign-ptas}]
    Every instance of \probDenseColLogic and of \probDensePartialOrderType is an instance of the problem in \cref{lem:dense-sign-ptas}, with the same objective.
\end{proof}

Collinearity constraints can force irrational coordinates, which our \PTAS outputs as real algebraic numbers.
Our proof combines three tools.
The first is a special case of a very general regularity lemma for semialgebraic hypergraphs. 

\begin{theorem}[{\cite[Theorem 1.3]{foxPachSukPolynomialRegularityLemma2016}; in this $k$-partite form \cite[Theorem 1.3]{tidorYuMultilevelPolynomialPartitioning2024}}]\label{thm:semialgebraic-regularity}
    For every $\eta>0$, there is a $K_0 = \mathcal{O}(\eta^{-6})$ such that every finite set $P \subseteq \R^2$ has a partition $\Pi$ into at most $K_0$ parts of size at most $\eta|P|$ each, such that
    \begin{equation*}
        \sum |\pi_1|\cdot|\pi_2|\cdot|\pi_3| \leq \eta|P|^3.
    \end{equation*}
    Here, the sum ranges over all triples $(\pi_1,\pi_2,\pi_3) \in \Pi^3$ that are not \emph{homogeneous}, that is, for which the orientation $\chi(p,q,r)$ is not the same for all $p \in \pi_1$, $q \in \pi_2$, and $r \in \pi_3$.
\end{theorem}

\begin{figure}[t]
    \centering
    \includegraphics{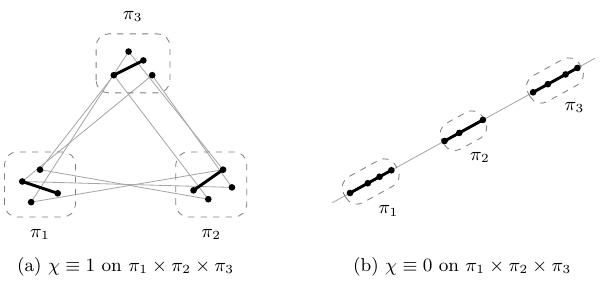}
    \caption{Two homogeneous triples of parts $(\pi_1,\pi_2,\pi_3)$: every choice of one point per part is oriented (a) counterclockwise or (b) collinear. By \cref{lem:segments}, the same holds for the segments (bold) between two points of each part.}
    \label{fig:homogeneous}
\end{figure}

In other words, all but at most $\eta|P|^3$ triples $(p,q,r)\in P^3$ lie in a product $\pi_1\times\pi_2\times\pi_3$ of a homogeneous triple of parts, so that replacing $p,q,r$ by any other points of their parts does not change the orientation; see \cref{fig:homogeneous}.

The second tool is an approximation scheme for dense constraint satisfaction problems over a constant-size domain with an additive error.
Every \PTAS in our paper uses it with a different objective function.

\begin{theorem}[{Yoshida and Zhou~\cite[Theorem 5]{yoshidaZhouApproximationSchemesSheraliAdams2014}}]\label{thm:dense-csp}
    For all fixed $K \in \mathbb{N}$ and $\eta > 0$, there is a deterministic polynomial-time algorithm that, given a set $\mathcal{V}$ of $n$ variables and an objective function $w_t : [K]^3 \to [0,1]$ for every $t \in \mathcal{V}^3$, computes a labeling $L : \mathcal{V} \to [K]$ with $\sum_{t} w_t(L(t)) \geq \max_{L'} \sum_t w_t(L'(t)) - \eta n^3$.
\end{theorem}

Here, $L(t)$ denotes the coordinate-wise application of $L$ to $t$.
Yoshida and Zhou state a weighted and randomized variant; the method of conditional expectations~\cite{ErdosSelfridge1973,Raghavan1988} derandomizes it, as the expected objective value under independent random labels can be evaluated in polynomial time.
The third tool is elementary.

\begin{lemma}\label{lem:segments}
    Let $s_1,s_2,s_3 \subseteq \R^2$ be segments and $\sigma \in \{-1,0,1\}$.
    If all eight triples $(q_1,q_2,q_3)$, where $q_r$ is an endpoint of $s_r$, have orientation $\chi(q_1,q_2,q_3) = \sigma$, then $\chi(p_1,p_2,p_3) = \sigma$ for all $p_1\in s_1$, $p_2 \in s_2$, $p_3 \in s_3$.
\end{lemma}
\begin{proof}
    The determinant $\det(p_2-p_1,p_3-p_1)$ is affine in each $p_r$ when the other two points are fixed. It is a convex combination of its eight values at endpoints, which all have sign~$\sigma$.
\end{proof}

\Cref{lem:segments} is what allows us to preserve exact collinearities: on a triple of segments certified to be collinear, we may choose the points freely.

\begin{proof}[Proof of \cref{lem:dense-sign-ptas}]
    Let $I$ be an instance with variables $X_1,\ldots,X_n$ and let $T$ be the set of triples $\{i,j,k\}$ with $i<j<k$ such that $I$ has a constraint on $X_i,X_j,X_k$; we write this constraint as $\chi(X_i,X_j,X_k)\in A_t$ for $t=\{i,j,k\}$, which is possible since swapping two variables negates the orientation.
    Then $|T| \geq \delta\binom{n}{3}$.

    \subparagraph{Lower bound on $\opt(I)$.}
    Place $X_1,\ldots,X_n$ with increasing first coordinates on the $x$-axis, on the parabola $y = x^2$, or on the parabola $y=-x^2$.
    Then all triples $(X_i,X_j,X_k)$ with $i<j<k$ have orientation $0$, $1$, or $-1$, respectively.
    As every $A_t$ is nonempty, one of these assignments satisfies at least a third of the constraints, so $\opt(I) \geq \frac{|T|}{3} \geq \frac{\delta}{36}n^3$ for $n \geq 6$.

    \subparagraph{Parameters.}
    Let $\eta \coloneqq \frac{\varepsilon\delta}{180}$, and let $K_0$ be as in \cref{thm:semialgebraic-regularity}.
    If $n \leq N_{\varepsilon,\delta} \coloneqq \max\{6, K_0/\eta\}$, we compute an optimal solution by enumerating representatives of all order types on $n$ points with an algorithm of Basu, Pollack, and Roy~\cite[Algorithm 13.9]{basuAlgorithmsRealAlgebraic2006}, in time depending only on $\varepsilon$ and $\delta$.
    From now on, let $n > N_{\varepsilon,\delta}$.

    \subparagraph{Structure of an optimal solution.}
    We first show that an optimal solution can be compressed to a constant-size configuration of segments together with an assignment of the variables to these segments, losing only few satisfied constraints.
    The idea is as follows.
    \Cref{thm:semialgebraic-regularity} groups the points of an optimal solution into a constant number of parts such that, for almost all triples of parts, the orientation of three points only depends on the parts they are taken from, not on the points themselves.
    We replace every part by a segment between two of its points.
    By \cref{lem:segments}, moving the points of every part anywhere on its segment preserves all these orientations, so only the segment endpoints and the assignment of variables to parts matter.
    The constraints we lose are those on triples of points with two points in a common part, with a point in a part with one point, which is too small for a segment, or in a triple of parts that is not homogeneous.

    Fix an optimal assignment and let $p_1,\ldots,p_n$ be the (distinct) points assigned to $X_1,\ldots,X_n$. Let $P = \{p_1,\ldots,p_n\}$, 
    let $\Pi$ be the partition of $P$ from \cref{thm:semialgebraic-regularity}, and let $K = |\Pi| \leq K_0$.
    Further, let $K' \leq K$ be the number of parts with at least two elements, and let $\pi_1,\ldots,\pi_{K'}$ be these parts.
    For every $a \in [K']$ , choose two distinct points $e_a^0, e_a^1 \in \pi_a$ for the endpoints of the segment that represent $\pi_a$, and define a labeling $L^*$ by $L^*(X_i) = a$ if $p_i \in \pi_a$ for some $a \in [K']$, and $L^*(X_i)=0$ otherwise, that is, if $p_i$ lies in a part of size one.

    For a \emph{sign table} $\tau$, which assigns an orientation in $\{-1,0,1\}$ to every triple of distinct elements of the set $E_{K'} \coloneqq \{e_a^b \mid a \in [K'], b \in \{0,1\}\}$ of symbols, and a labeling $L$ of the variables with $\{0\}\cup[K']$, we say that $t =\{i<j<k\} \in T$ is \emph{certified} if $a=L(X_i)$, $b=L(X_j)$, $c=L(X_k)$ are pairwise distinct elements of $[K']$ and there is a $\sigma \in A_t$ with $\tau(e_a^\alpha,e_b^\beta,e_c^\gamma) = \sigma$ for all $\alpha,\beta,\gamma\in\{0,1\}$.
    As the elements of $E_{K'}$ are indexed by their segment, a sign table also records which two of them are the endpoints of the same segment.
    Points $q_a^b \in \R^2$ \emph{realize} $\tau$ if $\chi(q_a^\alpha,q_b^\beta,q_c^\gamma) = \tau(e_a^\alpha,e_b^\beta,e_c^\gamma)$ for all triples of distinct elements of $E_{K'}$.
    Let $\tau^*$ be the sign table realized by the chosen points $e_a^b$, where we identify each symbol with the chosen point.
    We claim that all but at most $4\eta n^3$ of the constraints satisfied by $p_1,\ldots,p_n$ are certified by $\tau^*$ and $L^*$.
    At most $Kn^2 \leq \eta n^3$ triples contain a point of a part of size one.
    At most $n\sum_{\pi\in\Pi}\binom{|\pi|}{2} \leq \frac{\eta}{2} n^3$ triples contain two points of a common part, as $|\pi| \leq \eta n$ by \cref{thm:semialgebraic-regularity}.
    At most $\eta n^3$ triples lie in the product of a triple of parts that is not homogeneous.
    For every other triple $t = \{i<j<k\} \in T$ whose constraint is satisfied, the points $p_i,p_j,p_k$ lie in parts $\pi_a,\pi_b,\pi_c$ with pairwise distinct $a,b,c\in[K']$ such that $(\pi_a,\pi_b,\pi_c)$ is homogeneous; since $e_a^\alpha \in \pi_a$, $e_b^\beta \in \pi_b$, and $e_c^\gamma\in\pi_c$, all eight values $\tau^*(e_a^\alpha,e_b^\beta,e_c^\gamma)$ equal $\chi(p_i,p_j,p_k) \in A_t$.

    \subparagraph{The algorithm.}
    By the previous structural observations, an optimal solution is, up to a loss of $4\eta n^3$ constraints, described by the sign table $\tau^*$ of the $2K'$ segment endpoints, together with the labeling $L^*$ that assigns each variable to a segment.
    This description already yields an \NPTAS: a nondeterministic algorithm can guess $\tau^*$ and $L^*$,
which have constant and linear size, respectively, verify that $\tau^*$ is realizable, and place the points as in the third step below, satisfying all certified constraints.
    To obtain a deterministic algorithm, we have to find this description without knowing $p_1,\ldots,p_n$ or $\Pi$.
    For the constant-size sign table, we can afford to try all possibilities, while we approximately compute the labeling, as follows.

    First, to guess the segments, the algorithm enumerates all $K' \leq K_0$ and all sign tables $\tau$ on the $2K'$ elements of $E_{K'}$, and decides for each $\tau$ whether it is realized by $2K'$ distinct points in $\R^2$; if so, it computes such points $q_a^b$ with real algebraic coordinates~\cite[Algorithm 13.9]{basuAlgorithmsRealAlgebraic2006}.
    As $K_0$ depends only on $\varepsilon$ and $\delta$, this takes constant time.

    Second, for a fixed sign table $\tau$, deciding which variable goes on which segment is a dense constraint satisfaction problem over the constant-size domain $\{0\}\cup[K']$.
    We thus apply \cref{thm:dense-csp} with error $\eta$ to the objective functions $w_t(a,b,c) = 1$ if $t\in T$ is certified by $\tau$ for labels $a,b,c$, and $w_t \equiv 0$ otherwise.
    Among all finitely many realizable $\tau$, we choose the one where the resulting labeling $L$ certifies the most constraints.

    Third, we turn this description back into points.
    Let $q_a^b$ be the points realizing $\tau$ from the first step. We place every variable $X_i$ with $L(X_i) = a \neq 0$ at a point on the segment between $q_a^0$ and $q_a^1$, and every variable with label $0$ at an arbitrary point, each distinct from all previously placed points.
    This is possible as these segments have positive length.
    By \cref{lem:segments}, every certified constraint is satisfied by this assignment, no matter where on its segment each point is placed.

    Since $\tau^*$ is among the enumerated sign tables, and the labeling for it computed in the second step loses at most $\eta n^3$ constraints compared to $L^*$, the number of satisfied constraints is at least
    \begin{equation*}
        \opt(I) - 4\eta n^3 - \eta n^3 = \opt(I) - \frac{\varepsilon\delta}{36}n^3 \geq (1-\varepsilon)\opt(I).
    \end{equation*}
    Apart from the constant-time enumeration, the algorithm consists of a constant number of applications of \cref{thm:dense-csp} and a placement in polynomial time.
\end{proof}

\subsection{A \PTAS for \probDenseStretchability}\label{sec:stretchability-ptas}

\begin{theorem}\label{thm:dense-stretchability-ptas}
    For every fixed $\delta \in (0,1]$, \probDenseStretchability admits a \PTAS.
\end{theorem}

We translate \probDenseStretchability into orientation constraints by the standard point-line duality, which maps a point $p=(a,b)$ to the line $\ell_p$ given by $y = ax+b$.

\begin{lemma}[folklore, see e.g.~{\cite{goodmanPollackTheoremOrderedDuality1982}}, {\cite[Sec.~5.2]{felsnerGoodmanPseudolineArrangements2017}}]\label{lem:duality}
    Let $p_r = (a_r,b_r)$ for $r \in \{1,2,3\}$ with $a_1<a_2<a_3$, and let $\ell_r \coloneqq \ell_{p_r}$.
    Then $\Lex(\ell_1,\ell_2,\ell_3)$, $\Rev(\ell_1,\ell_2,\ell_3)$, and $\Conc(\ell_1,\ell_2,\ell_3)$ hold if and only if $\chi(p_1,p_2,p_3)$ is $-1$, $1$, and $0$, respectively.
\end{lemma}
\begin{proof}
    The crossing of $\ell_r$ and $\ell_s$ has the first coordinate $x_{rs} = (b_s-b_r)/(a_r-a_s)$.
    A direct computation gives
    \begin{equation*}
        x_{12} - x_{13} = \frac{\det(p_2-p_1,p_3-p_1)}{(a_1-a_2)(a_1-a_3)} \qquad\text{and}\qquad (a_3-a_1)\,x_{13} = (a_2-a_1)\,x_{12} + (a_3-a_2)\,x_{23}.
    \end{equation*}
    The denominator on the left is positive, so $x_{12}-x_{13}$ has the sign $\chi(p_1,p_2,p_3)$.
    By the identity on the right, $x_{13}$ is a convex combination of $x_{12}$ and $x_{23}$, which implies the claim.
\end{proof}

Lines with strictly increasing slopes correspond to points with strictly increasing first coordinates.
By \cref{lem:duality}, \probDenseStretchability is thus equivalent to the problem of maximizing the number of satisfied orientation constraints $\chi(X,Y,Z) = \sigma$ with $\sigma \in \{-1,0,1\}$ on variables $X<Y<Z$ by an assignment of the variables to points in $\R^2$ whose first coordinates are strictly increasing along~$<$.
Here, the constraints $\Lex(X,Y,Z)$, $\Rev(X,Y,Z)$, and $\Conc(X,Y,Z)$ correspond to $\sigma = -1$, $\sigma=1$, and $\sigma=0$, respectively.

\begin{proof}[Proof of \cref{thm:dense-stretchability-ptas}]
    By \cref{lem:duality}, it suffices to give a \PTAS for the reformulated problem.
    Let $X_1<\dots<X_n$ be its variables, and let $T$ and $A_t = \{\sigma_t\}$ for $t\in T$ be as in the proof of \cref{lem:dense-sign-ptas}.
    We only describe the changes to that proof.

    \subparagraph{Lower bound on $\opt(I)$.}
    The three assignments used in the proof of \cref{lem:dense-sign-ptas} already have increasing first coordinates, so again $\opt(I) \geq \frac{\delta}{36}n^3$.
    For small $n$, we additionally prescribe the order of the first coordinates when enumerating order types.

    \subparagraph{Structure of an optimal solution.}
    Let $p_1,\ldots,p_n$, $P$, $\Pi$, and $\pi_1,\ldots,\pi_{K'}$ be as before.
    As segment endpoints $e_a^0, e_a^1$, we now choose the points of $\pi_a$ with minimum and maximum first coordinate, respectively.
    Then every point of $\pi_a$ lies between $e_a^0$ and $e_a^1$ in the order of first coordinates.
    As the endpoints are points of $P$, we can write $e_a^b = p_{g(a,b)}$ for an injective map $g : [K']\times\{0,1\} \to [n]$; since the indices of the points follow the order of their first coordinates, $g(a,0) < g(a,1)$.
    We call a label $a \in [K']$ \emph{allowed} for $X_i$ if $g(a,0) \leq i \leq g(a,1)$; by the choice of endpoints, $L^*(X_i)$ is allowed for every $X_i$ in a part with at least two elements.
    We modify $L^*$ by giving all other variables the label $0$ as well.
    The claim that all but at most $4\eta n^3$ satisfied constraints are certified by $\tau^*$ and $L^*$ remains true, as the endpoints are still points of their parts.

    \subparagraph{The algorithm.}
    In addition to $\tau$, the algorithm guesses the map $g : [K']\times\{0,1\} \to [n]$, which gives at most $n^{2K'}$ possibilities, that is, polynomially many for fixed $\varepsilon$ and $\delta$.
    When testing whether $\tau$ is realizable, it additionally requires that the first coordinates of the points $q_a^b$ are ordered as the indices $g(a,b)$.
    In the constraint satisfaction problem, we additionally let the objective function $w_t$ be $0$ whenever one of the labels is not allowed for its variable.
    Afterwards, we replace every label that is not allowed by $0$, which does not decrease the objective value.
    Since $L^*$ only uses allowed labels, this loses again at most $\eta n^3$ constraints compared to $L^*$.

    For the placement, we choose first coordinates $\xi_1<\dots<\xi_n$ such that $\xi_{g(a,b)}$ is the first coordinate of $q_a^b$; this is possible as the latter are ordered as their indices.
    We place every $X_i$ with a label $a \neq 0$ at the point with first coordinate $\xi_i$ on the segment between $q_a^0$ and $q_a^1$, which exists as $a$ is allowed for $X_i$, and every $X_i$ with label $0$ at any point with first coordinate $\xi_i$.
    The resulting points have strictly increasing first coordinates, and by \cref{lem:segments}, they satisfy all certified constraints.
    The same calculation as in the proof of \cref{lem:dense-sign-ptas} shows that at least $(1-\varepsilon)\opt(I)$ constraints are satisfied.
\end{proof}

\subsection{A \PTAS for \probDenseETR}\label{sec:dense-etr-ptas}

\begin{theorem}\label{thm:dense-etr-ptas}
    For every fixed $\delta \in (0,1]$, \probDenseETR admits a \PTAS.
\end{theorem}

As in \cref{sec:dense-order-type-ptas}, the proof reduces to a dense instance of a constraint satisfaction problem over a domain whose size depends only on the approximation guarantee $\varepsilon$ and the density $\delta$, which we approximate using \cref{thm:dense-csp}.
To this end, we argue that one can replace the natural domain $[1/2,2]$ with such a finite domain while losing only few constraints.
The two main observations of the proof are that \textbf{(i)} ignoring all constraints that are not addition constraints on three distinct variables only leads to a lower-order error term and that \textbf{(ii)} the remaining system of constraints $J$ admits an assignment $\varphi^* : \mathcal{V} \to R^*$ with at most $|R^*| \leq c=c(\varepsilon,\delta)$ distinct values that is off from $\opt(J)$ by a sufficiently small additive error.
Note that instead of $R^*$, $\varphi^*$ could map to any set of the same size with the same \emph{sum pattern}, that is, where $r_i+r_j=r_k$ for the same triples $(i,j,k) \in [|R^*|]^3$. 
For fixed $c$, there are only finitely many such patterns on at most $c$ values.
A polynomial time algorithm can therefore enumerate in constant time one representative $R$ for each pattern that can be realized in $[1/2,2]$, and apply \cref{thm:dense-csp} with the constant-sized union of representatives $\bigcup R$ as the desired finite domain.
Since the pattern of $R^*$ will be enumerated, the resulting assignment $\varphi$ will have a value that differs from the optimum $\varphi^*$ only by a further additive~error.

\subsubsection{Restricting the set of constraints}

Throughout this subsection, an addition constraint $X+Y=Z$ is \emph{proper} if $X$, $Y$, and $Z$ are pairwise distinct.
For every proper addition constraint we fix one of its two orderings, so that it can be written as $X_i + X_j = X_\ell$ for a unique ordered triple $(i,j,\ell)$ of distinct indices.
All other constraints, that is, identity constraints, inversion constraints, and addition constraints in which some variable appears twice, are \emph{improper}.
In a dense instance with pairwise distinct constraints, there are only few of them.

\begin{lemma}\label{lem:discard-improper}
    Let $I$ be an instance of \probDenseETR with $n$ variables, and let $J$ be the instance consisting of the proper addition constraints of $I$.
    Then $I$ has at most $5n^2$ improper constraints.
    In particular, $\opt(J) \geq \opt(I) - 5n^2$ and $|J| \geq \delta\binom{n}{3} - 5n^2$.
\end{lemma}
\begin{proof}
    As the constraints of $I$ are pairwise distinct, there are at most $5n^2$ constraints that are not addition constraints with distinct variables.
    The remaining claims follow as $I$ has at least $\delta\binom{n}{3}$ constraints and every assignment satisfies at most $5n^2$ improper ones.
\end{proof}

\subsubsection{Restricting to Few Values}

Unlike in a finite-domain problem, we cannot try all values of a variable, and an optimal solution may well use $n$ different ones.
Fortunately, a few values already do almost as well: if we keep only the $k$ most frequent values, we lose just the constraints that contain a rare value, and there are not many of these, as any two values of an addition constraint determine the third.

\begin{lemma}\label{lem:few-values}
    Let $J$ be an instance of \probBoundedETR with $n$ variables whose constraints are pairwise distinct proper addition constraints.
    For every integer $k \geq 1$, there is an assignment $\varphi$ of the variables to $[\frac{1}{2},2]$ that takes at most $k$ distinct values and satisfies at least $\opt(J) - \frac{3n^3}{k}$ constraints of $J$.
\end{lemma}
\begin{proof}
    Let $\varphi^*$ be an optimal assignment for $J$, and let $S$ be the set of the $k$ values taken most often by $\varphi^*$, or the set of all its values if there are fewer than $k$.
    Every value $v \notin S$ is taken by at most $n/k$ variables, as otherwise each of the $k$ values in $S$ would also be taken by more than $n/k$ variables, so that more than $n$ variables would have a value in $S$.

    We bound the number of constraints $X_i+X_j=X_\ell$ satisfied by $\varphi^*$ with $\varphi^*(X_\ell) \notin S$.
    Fix one of the at most $n^2$ choices of $(i,j)$.
    Every satisfied constraint $X_i+X_j=X_\ell$ requires $\varphi^*(X_\ell) = v$ for the single value $v \coloneqq \varphi^*(X_i) + \varphi^*(X_j)$, so $X_\ell$ must be one of the variables that $\varphi^*$ assigns the value $v$.
    If $v \notin S$, then there are at most $n/k$ such variables, and hence at most $n/k$ choices for $\ell$.
    Hence there are at most $n^3/k$ such constraints.
    As fixing any two values of an addition constraint also determines the third by subtraction, the same bound holds for the constraints with $\varphi^*(X_i) \notin S$ and for those with $\varphi^*(X_j)\notin S$.
    Thus, at most $3n^3/k$ satisfied constraints involve a value outside $S$.

    Let $\varphi$ be obtained from $\varphi^*$ by replacing every value outside $S$ by an arbitrary element of $S$.
    Then $\varphi$ takes at most $k$ values in $[\frac{1}{2},2]$, and every constraint satisfied by $\varphi^*$ that only involves values in $S$ is still satisfied.
    With three positions, at most $n^2$ choices for the other two indices, and at most $n/k$ choices for the remaining one, $\varphi$ thus satisfies at least
    \begin{equation*}
        \opt(J) - 3 \cdot n^2 \cdot \frac{n}{k} = \opt(J) - \frac{3n^3}{k}
    \end{equation*}
    constraints of $J$.
\end{proof}

\subsubsection{Restricting to a Finite Domain}

\Cref{lem:few-values} only shows the existence of a good assignment with few values; we do not know these values.
However, whether a constraint is satisfied only depends on which sums among these values hold, not on the values themselves.
So instead of guessing the values, we enumerate all possible addition relations among $k$ values and fix one rational representative for each, which yields a finite set of candidate values that does not depend on the instance.
Fix an integer $k \geq 1$.
For every relation $R \subseteq [k]^3$, consider the system of linear constraints
\begin{equation}\label{eq:alphabet-lp}
    a_p + a_q - a_r = 0 \quad \text{for all } (p,q,r) \in R, \qquad\qquad \tfrac{1}{2} \leq a_p \leq 2 \quad \text{for all } p \in [k],
\end{equation}
in the variables $a_1,\ldots,a_k$.
If it is feasible, we fix one rational solution $(a^R_1,\ldots,a^R_k)$, which can be computed exactly by linear programming.
We do not require the values $a^R_p$ to be distinct, nor that triples outside $R$ violate the equation, since satisfying additional equations does no harm.

Let $D_k$ be the set of all values $a^R_p$, over all relations $R \subseteq [k]^3$ for which \eqref{eq:alphabet-lp} is feasible and all $p\in[k]$.
In other words, we collect the representatives of all relations that $k$ values in $[\frac{1}{2},2]$ can possibly have into a single set.
We take all of them because we do not know which relation the good assignment from \cref{lem:few-values} has; whichever it is, its representative values are contained in $D_k$.
Since there are $2^{k^3}$ relations, each contributing at most $k$ values, $D_k \subseteq \mathbb{Q} \cap [\frac{1}{2},2]$ has at most $k 2^{k^3}$ elements, and it can be computed by solving $2^{k^3}$ linear programs with $k$ variables each, that is, in time depending only on $k$.
It is nonempty, as \eqref{eq:alphabet-lp} is feasible for $R=\emptyset$.
Crucially, $D_k$ depends only on $k$, and not on the variables or constraints of the instance, so it can be computed without knowing an optimal solution.

\begin{lemma}\label{lem:universal-alphabet}
    Let $J$ be as in \cref{lem:few-values} and $k \geq 1$.
    There is an assignment of the variables of $J$ to $D_k$ that satisfies at least $\opt(J) - \frac{3n^3}{k}$ constraints of $J$.
\end{lemma}
\begin{proof}
    Let $\varphi$ be the assignment from \cref{lem:few-values}, and let $b_1,\ldots,b_k$ be its values, repeating values if $\varphi$ takes fewer than $k$ of them.
    Let $R^* = \{(p,q,r) \in [k]^3 \mid b_p + b_q = b_r\}$.
    As $(b_1,\ldots,b_k)$ satisfies \eqref{eq:alphabet-lp} for $R^*$, this system is feasible, and $a_p \coloneqq a^{R^*}_p \in D_k$ is defined for all $p \in [k]$.
    Assign $a_p$ to every variable $X_i$ with $\varphi(X_i) = b_p$, choosing one such $p$ consistently if several $b_p$ coincide.
    Every constraint $X_i + X_j = X_\ell$ satisfied by $\varphi$ has $\varphi(X_i) = b_p$, $\varphi(X_j) = b_q$, and $\varphi(X_\ell) = b_r$ for some $(p,q,r) \in R^*$, so it is satisfied by the new assignment, as $a_p + a_q = a_r$.
\end{proof}

\subsubsection{Proof of \texorpdfstring{\cref{thm:dense-etr-ptas}}{Theorem \ref*{thm:dense-etr-ptas}}}

\begin{proof}[Proof of \cref{thm:dense-etr-ptas}]
    Let $I$ be an instance of \probDenseETR with variables $X_1,\ldots,X_n$, and let $\varepsilon\in(0,1)$.
    Let $\eta \coloneqq \frac{\varepsilon\delta}{576}$ and $k \coloneqq \lceil 3/\eta \rceil$.

    \subparagraph{Small instances.}
    If $n < 5/\eta$, then $I$ has at most $n + n^2 + n^3 \leq 3n^3 < 375/\eta^3$ constraints, a number depending only on $\varepsilon$ and $\delta$, as $\eta = \frac{\varepsilon\delta}{576}$.
    We compute an optimal solution by enumerating all subsets of constraints, deciding for each whether it can be satisfied with values in $[\frac{1}{2},2]$, and computing a solution with real algebraic values for a largest such subset~\cite[Algorithm 13.9]{basuAlgorithmsRealAlgebraic2006}.
    This takes time depending only on $\varepsilon$ and $\delta$.
    From now on, let $n \geq 5/\eta$; in particular $n \geq 6$ and $n \geq 120/\delta$.

    \subparagraph{Lower bound on $\opt(I)$.}
    Let $J$ be the instance consisting of the proper addition constraints of $I$.
    If every variable is independently assigned $1$ or $2$ with probability $\frac{1}{2}$ each, then every constraint $X_i+X_j=X_\ell$ of $J$ is satisfied with probability at least $\frac{1}{8}$, namely if $X_i$ and $X_j$ are assigned $1$ and $X_\ell$ is assigned $2$; a similar idea appears in~\cite{stadeProbabilisticallyCheckableProofs2026}.
    By \cref{lem:discard-improper}, $|J| \geq \delta\binom{n}{3} - 5n^2 \geq \frac{\delta n^3}{24}$, using $\binom{n}{3} \geq \frac{n^3}{12}$ and $5n^2 \leq \frac{\delta n^3}{24}$, which hold as $n \geq 6$ and $n \geq 120/\delta$.
    Hence,
    \begin{equation}\label{eq:dense-etr-lower}
        \opt(I) \geq \opt(J) \geq \frac{|J|}{8} \geq \frac{\delta n^3}{192}.
    \end{equation}

    \subparagraph{The algorithm.}
    We compute $D_k = \{d_1,\ldots,d_{|D_k|}\}$, which takes constant time, as $k$ depends only on $\varepsilon$ and $\delta$.
    We then apply \cref{thm:dense-csp} with error $\eta$ and the domain $[|D_k|]$ to the objective functions $w_t$ for $t = (X_i,X_j,X_\ell)$ given by $w_t(a,b,c) = 1$ if $X_i+X_j=X_\ell$ is a constraint of $J$ and $d_a + d_b = d_c$, and $w_t \equiv 0$ otherwise.
    As every constraint of $J$ corresponds to exactly one ordered triple, the objective value of a labeling $L$ is the number of constraints of $J$ satisfied by the assignment $X_i \mapsto d_{L(X_i)}$.
    We output this assignment for the labeling $L$ computed by \cref{thm:dense-csp}.
    Its values are rational numbers in $[\frac{1}{2},2]$, and it runs in polynomial time for fixed $\varepsilon$ and $\delta$, as $|D_k|$ and $\eta$ depend only on $\varepsilon$ and $\delta$.
    Along the way, we lose constraints in three places: at most $5n^2$ improper constraints by passing from $I$ to $J$ (\cref{lem:discard-improper}), at most $\frac{3n^3}{k}$ constraints of $J$ by restricting the values to $D_k$ (\cref{lem:universal-alphabet}), and at most $\eta n^3$ constraints because \cref{thm:dense-csp} only finds a labeling that is optimal up to this additive error.

    \subparagraph{Approximation guarantee.}
    Adding up these three losses, the output satisfies at least
    \begin{equation*}
        \opt(J) - \frac{3n^3}{k} - \eta n^3 \;\geq\; \opt(I) - 5n^2 - \frac{3n^3}{k} - \eta n^3 \;\geq\; \opt(I) - 3\eta n^3
    \end{equation*}
    constraints of $I$, using $5n^2 \leq \eta n^3$ for $n \geq 5/\eta$ and $3/k \leq \eta$.
    By \eqref{eq:dense-etr-lower}, $3\eta n^3 = \frac{\varepsilon\delta}{192} n^3 \leq \varepsilon\opt(I)$, so at least $(1-\varepsilon)\opt(I)$ constraints are satisfied.
\end{proof}

\subsection{A Faster \PTAS for Rank-3 Matroid \texorpdfstring{$\mathbb{R}$}{R}-Realizability}\label{app:rank-3-matroids}
We start with a brief introduction to simple rank-3 matroids and refer to Oxley~\cite{Oxley2011matroid} for more background.
For a finite set $\mathcal{V}$ and $\mathcal{B} \subseteq \binom{\mathcal{V}}{3}$, the pair $M = (\mathcal{V},\mathcal{B})$ is a \emph{rank-3 matroid} with \emph{bases} $\mathcal{B}$ if the following two axioms hold.
\begin{itemize}
    \item[](B1)\quad $\mathcal{B} \neq \emptyset$.
    \item[](B2)\quad For all $B_1,B_2 \in \mathcal{B}$ and every $i \in B_1 \setminus B_2$, there is some $j \in B_2 \setminus B_1$ with $(B_1 \setminus \{i\}) \cup \{j\} \in \mathcal{B}$.
\end{itemize}
It is \emph{simple} if every two elements of $\mathcal{V}$ are contained in a common basis.
A \emph{line} of $M$ is a maximal subset of $\mathcal{V}$ with at least two elements that contains no basis.
We only use that every two distinct elements of $\mathcal{V}$ lie in exactly one line, and that every set of three elements that is not a basis lies in a line (see~\cite[Section 1.5]{Oxley2011matroid}).
The noncollinear triples of a point set are the prime example.

\begin{lemma}[{\cite[Proposition 1.5.1]{Oxley2011matroid}}]\label{lem:affine-matroid}
    Let $P \subseteq \R^2$ be a finite set of points, not all on a common line.
    Then the noncollinear triples of $P$ are the bases of a simple rank-3 matroid on $P$, the \emph{affine matroid} of $P$.
\end{lemma}

When restricting \probColLogic to instances, in which the sets of variables with an $\NCol$-constraint are the bases $\mathcal{B}$ of a simple rank-3 matroid $M = (\mathcal{V},\mathcal{B})$ we get the problem {\textsc{Rank-3 Matroid}
$\mathbb{R}$\textsc{-Representability}.

\begin{problem}{\textsc{Rank-3 Matroid}
$\mathbb{R}$\textsc{-Representability}
(optimization version)}
\begin{itemize}
    \item \textbf{Input:} A simple rank-3 matroid
    $M=(V,\mathcal{B})$, given by its ground set $V$ and its
    collection of bases $\mathcal{B}\subseteq\binom{V}{3}$.

    \item \textbf{Task:} Find an injective map
    $\varphi:V\to\mathbb{R}^2$ maximizing
    \[
    \begin{aligned}
        &\left|\left\{
            T\in\mathcal{B} :
            \varphi(T)\text{ is noncollinear}
        \right\}\right|\\
        &\qquad+
        \left|\left\{
            T\in\binom{V}{3}\setminus\mathcal{B} :
            \varphi(T)\text{ is collinear}
        \right\}\right|,
    \end{aligned}
    \]
    where $\varphi(T)=\{\varphi(v):v\in T\}$.
    We denote the maximum by $\operatorname{OPT}(M)$.
\end{itemize}
\end{problem}

All constraints can be satisfied if and only if $M$ is the affine matroid of some point set, which is $\ER$-complete to decide~\cite{mnevUniversalityTheorems1988,kimRepresentingMatroidsReals2024}.
By \cref{lem:dense-sign-ptas} with $\delta=1$, the maximization version of the problem admits a \PTAS, which however, requires computing all order types of small cardinality. In the following we show that actually a much simpler, and realistically efficient approximation algorithm suffices. 
As the crucial ingredient for this algorithm, we show that instances of \probRankThreeMatroid admit solutions with small witnesses that satisfy \mbox{$(1-o(1))\binom{n}{3}$} constraints, and that these can be found in polynomial time:

\begin{lemma}\label{lem:matroid-greedy}
    Given an instance of \probRankThreeMatroid with $n$ variables, an injective assignment $\varphi : \mathcal{V} \to [n]\times[n^2]$ that satisfies all $\NCol$-constraints and all but at most $2\sqrt{n/3}\binom{n}{2}$ $\Col$-constraints can be computed in time $\BigO(n^3)$.
\end{lemma}
\begin{proof}
    Let $t \coloneqq \sqrt{3n}$.
    We place the variables column by column, starting with column $1$: while the set $S$ of unplaced variables of some line $L$ has size at least $t$, we place $S$ on the next column, and afterwards, we place each remaining variable on its own column.
    Within column $i$, we place each variable on a point of $\{i\}\times[n^2]$ that is not yet occupied and not on a line through two placed points in other columns.
    Fewer than $n + \binom{n}{2} \leq n^2$ points are excluded, and at most $n$ columns are used.
    Consider a collinear triple of points and let $Z$ be its last placed variable.
    If the two other variables are both in other columns, then $Z$ avoids the line through their points.
    If exactly one of them is in the column of $Z$, then the line through their points meets this column only in the point of that variable.
    Hence, $\varphi$ maps exactly the triples within a column to collinear points.
    As every column is contained in a line, and lines contain no bases, all $\NCol$-constraints are satisfied.

    For every $\Col$-constraint on some $\{X,Y,Z\}$, the set $\{X,Y,Z\}$ lies in a line $L'$, which is unique.
    Suppose that $\varphi$ violates this constraint.
    If $X$ is placed first among $X,Y,Z$ on a column $S \subseteq L$ of the while loop, then $Y,Z \notin S$, as otherwise $L=L'$ and $X,Y,Z$ were all unplaced, so $\{X,Y,Z\}\subseteq S$.
    So $L \neq L'$, and $X$ is the unique element of $L \cap L'$.
    Thus, the round of the while loop together with $Y$ and $Z$ determines $\{X,Y,Z\}$.
    As each of the at most $n/t$ rounds removes at least $t$ variables, at most $\frac{n}{t}\binom{n}{2}$ violated constraints arise in this way.
    Otherwise, $X,Y,Z$ all lie in the set $R_{L'}$ of variables of $L'$ that remain after the while loop, where $|R_{L'}| < t$.
    As every pair of variables lies in exactly one line, at most
    \[
        \sum_{L'} \binom{|R_{L'}|}{3} \leq \frac{t}{3}\sum_{L'}\binom{|R_{L'}|}{2} \leq \frac{t}{3}\binom{n}{2}
    \]
    violated constraints arise in this way, and $\frac{n}{t}+\frac{t}{3} = 2\sqrt{n/3}$.

    For the running time, we store the constraints in a table with $n^3$ entries and compute all lines in time $\BigO(n^3)$, by computing the line through every pair of variables.
    As every pair lies in exactly one line, the lines have total size at most $n^2$, so every round of the while loop takes time $\BigO(n^2)$.
    Placing a variable takes time $\BigO(n^2)$, as there are $\BigO(n^2)$ pairs of placed points.
\end{proof}

\begin{theorem}\label{thm:matroid-ptas}
    The optimization version of \textsc{Rank-3 Matroid}
$\mathbb{R}$\textsc{-Representability} admits a \PTAS with running time $\BigO(n^3) + 2^{\BigO(\varepsilon^{-2}\log(1/\varepsilon))}$.
\end{theorem}
\begin{proof}
    If $n \geq \max\{4, 48/\varepsilon^2\}$, we output the assignment of \cref{lem:matroid-greedy}.
    It violates at most $2\sqrt{n/3}\binom{n}{2} = \frac{2\sqrt{3n}}{n-2}\binom{n}{3} \leq \frac{4\sqrt{3}}{\sqrt{n}}\binom{n}{3} \leq \varepsilon\binom{n}{3}$ constraints, so it satisfies at least $(1-\varepsilon)\binom{n}{3} \geq (1-\varepsilon)\opt$ constraints.
    Otherwise, $n = \BigO(\varepsilon^{-2})$, and we compute an optimal solution by enumerating representatives of all order types on $n$ points~\cite[Algorithm 13.9]{basuAlgorithmsRealAlgebraic2006} in time $n^{\BigO(n)} = 2^{\BigO(\varepsilon^{-2}\log(1/\varepsilon))}$.
\end{proof}

\section{Conclusion}
We have proven the first \ER-hardness gaps for some important geometric \ER-complete problems.
In contrast, when restricting to dense instances we find that these problems admit polynomial-time approximation schemes.
Together with the \PTAS for the rectilinear crossing number of dense graphs~\cite{foxPachSuk2019rectilinear}, this suggests that, as in \NP~\cite{arora1999polynomial}, dense instances of \ER-hard problems are often easier to approximate than general ones.

We conclude with some open questions.
Which other \ER-complete problems have a hardness gap? Which admit a \PTAS or at least an \NPTAS?
Finally, our hardness gaps are tiny, and our approximation schemes have very large constants.
It would be interesting to determine better constants.
For example, in the special case of \probColLogic in which instances represent rank-3 matroids, a simple greedy algorithm yields a \PTAS with running time $\BigO(n^3) + 2^{\BigO(\varepsilon^{-2}\log(1/\varepsilon))}$, without hidden large constants  (see \cref{app:rank-3-matroids}).

\bibliographystyle{plainurl} 
\bibliography{references}

\subparagraph*{AI Statement} Most results of this paper were generated with the assistance of large language models.
The exception is the reduction to \probColLogic in \cref{sec:partial-col-logic}, which was conceptualized by the authors.
All responsibility for the content of this work stays with the authors.

\end{document}